\documentclass[sigconf]{acmart}

\newif\ifreb
\rebfalse     

\usepackage{xcolor} 
\usepackage[normalem]{ulem} 

\newcommand{\rebadd}[1]{\ifreb\textcolor{red}{#1}\else#1\fi}
\newcommand{\rebdel}[1]{\ifreb\textcolor{red}{\sout{#1}}\else\relax\fi}
\newcommand{\rebrep}[2]{\rebdel{#1}\rebadd{#2}}

\usepackage{booktabs}
\usepackage{array}
\usepackage{amsmath}

\usepackage{enumitem}

\usepackage{tikz}

\AtBeginDocument{%
  }

\copyrightyear{2027}
\acmYear{2027}
\setcopyright{cc}
\setcctype{by}
\acmConference[IUI '27]{32nd International Conference on Intelligent User Interfaces}{February 08--11, 2027}{Helsinki, Finland}
\acmBooktitle{32nd International Conference on Intelligent User Interfaces (IUI '27), February 08--11, 2027, Helsinki, Finland}
\acmDOI{10.1145/3817122.3872772}
\acmISBN{979-8-4007-2765-8/2027/02}

\begin{document}

\title[Revisage Analytics]{What to Revise, How Much Help? Effectiveness-Aware Argument Diagram and Progressive AI Feedback for Agency, Calibrated Reliance, Authorship, and Voice}

\author{Natasha Atmadja}
\authornote{Both authors contributed equally to this research.}
\email{natasha.atmadja23@student.xjtlu.edu.cn}
\orcid{0009-0009-1813-617X}
\affiliation{%
\department{Academy of Artificial Intelligence and Advanced Technology}
  \institution{Xi'an Jiaotong-Liverpool University}
  \city{Suzhou}
  \state{Jiangsu}
  \country{China}}

\author{Erick Purwanto}
\authornotemark[1]
\authornote{Corresponding author.}
\email{erick.purwanto@xjtlu.edu.cn}
\orcid{0000-0001-6497-6721}
\affiliation{%
  \department{Academy of Artificial Intelligence and Advanced Technology}
  \institution{Xi'an Jiaotong-Liverpool University}
  \city{Suzhou}
  \state{Jiangsu}
  \country{China}}

\author{Yihui Li}
\email{hnlgxylyh@163.com}
\orcid{0009-0007-4123-2210}
\affiliation{%
    \department{School of Foreign Languages}
  \institution{Xiangtan University}
  \city{Xiangtan}
  \state{Hunan}
  \country{China}}
  
\author{J. Elliott Casal}
\email{jecasal@memphis.edu}
\orcid{0000-0002-8920-9120}
\affiliation{%
  \department{Department of English/Institute for Intelligent Systems}
  \institution{University of Memphis}
  \city{Memphis}
  \state{Tennessee}
  \country{United States}}

\author{Detong Xia}
\authornotemark[2]
\email{Detong.Xia@xjtlu.edu.cn}
\orcid{0000-0003-2726-6960}
\affiliation{%
  \department{Department of Applied Linguistics and Language Sciences}
  \institution{Xi'an Jiaotong-Liverpool University}
  \city{Suzhou}
  \state{Jiangsu}
  \country{China}}
\renewcommand{\shortauthors}{Atmadja \& Purwanto et al.}

\DeclareRobustCommand{\cnum}[1]{%
  \tikz[baseline=(char.base)]{%
    \node[
      circle,
      draw,
      inner sep=1pt,
      minimum size=2ex,
      font=\scriptsize
    ] (char) {#1};%
  }%
}

\begin{abstract}
Intelligent writing assistants can improve drafts quickly, but immediate one-shot rewrites may bypass the reflective work through which writers exercise agency, calibrate reliance on AI, maintain authorship, and preserve their voice. We present Revisage Analytics, a student-facing intelligent writing interface for argumentative revision that combines an effectiveness-aware Crossley argument diagram with Staged Feedback. The interface visualizes missing argument elements, support relationships, and the relative effectiveness of individual argumentative elements, allowing writers to inspect the structure of a draft before acting on feedback. Revisage Analytics then progressively reveals feedback across three levels on writer's request: location cues that identify where argumentative elements are missing, weak, or weakly connected; indirect hints that support self-correction; and optional direct revisions with explanations and justifications that writers can request on demand. We evaluated Revisage Analytics through a mixed-methods study combining a randomized comparison against a diagram-matched immediate-feedback condition, interaction-log analysis, stimulated-recall interviews, and expert linguistic review. Compared with Immediate Feedback, Staged Feedback produced significantly higher self-reported calibrated reliance, authorship, and voice preservation. Many staged-feedback sessions ended without direct corrections, while linguistic analysis showed that writers who accessed corrections often reworked them into self-authored language rather than simply transferring AI wording. Interaction logs and interviews showed writers navigating the diagram non-sequentially and revising deliberately before requesting corrections. We contribute revision-by-escalation: a mixed-initiative interaction paradigm that combines inspectable, effectiveness-aware argument diagnostics with writer-controlled escalation of AI help, together with comparative and process evidence that making both revision targets and assistance intensity negotiable can support deliberate revision, calibrated reliance, authorship, and voice.
\end{abstract}



\begin{teaserfigure}
  \includegraphics[width=\textwidth]{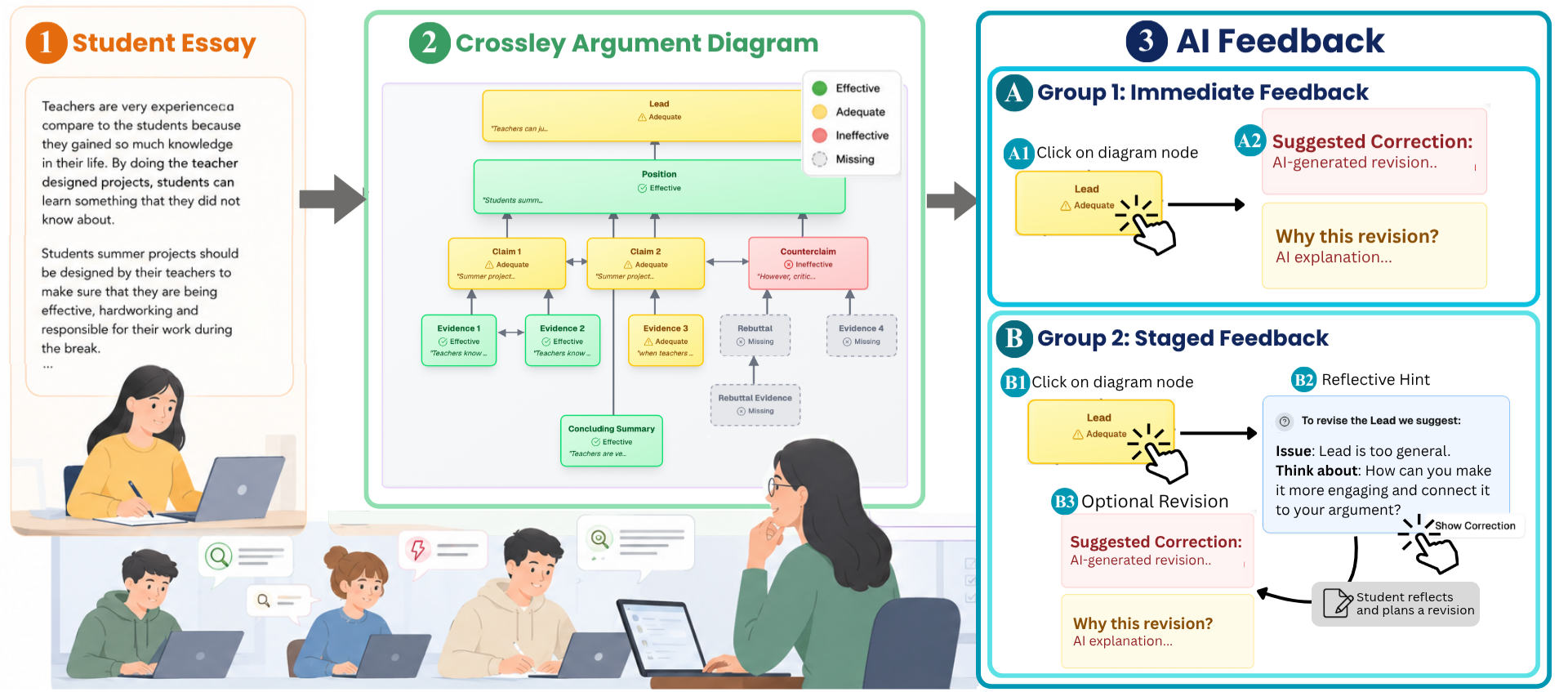}
  \caption{\textbf{System overview. \cnum{1} Student essays are converted into an effectiveness-aware Crossley argument diagram \cnum{2} that visualizes argumentative structure and the quality of individual elements. Selecting a diagram node reveals \cnum{3} AI feedback under one of two designs: \cnum{A} Immediate Feedback, which directly presents a \cnum{A2} Revision suggestion and explanation, or \cnum{B}Staged Feedback, which first provides a \cnum{B2} reflective hint and allows students to reveal the \cnum{B3} suggested revision only when needed.}}
  \Description{Overview of Revisage Analytics. A student essay (1) is converted into an argument diagram whose nodes are colored by effectiveness (2). Selecting a node opens AI feedback (3) in one of two designs. In Immediate Feedback (A), the panel shows a revision suggestion and explanation at once (A2). In Staged Feedback (B), the panel first shows a reflective hint (B2), and the suggested revision appears only after the student chooses to reveal it (B3).}
  \label{fig:cover-figure}
\end{teaserfigure}


\maketitle

\section{Introduction}

Writing support is shifting from rule-based aids toward generative systems that participate directly in planning, drafting, and revision \cite{LeeLiangYang2022CoAuthor, LiLiangPengYin2024ValueBenefitsConcerns, DhillonEtAl2024ScaffoldingCoWriting}. Generative assistance can reduce effort, help writers overcome blank-page friction, and increase perceived productivity and confidence \cite{LeeLiangYang2022CoAuthor, LiLiangPengYin2024ValueBenefitsConcerns}. Yet the same design move that makes writing faster can also make revision less human-centered by shrinking the moments in which writers diagnose problems, compare alternatives, and decide how a draft should change \cite{DhillonEtAl2024ScaffoldingCoWriting}. Recent HCI research points to a tension between assistance and authorship: stronger AI content generation can improve output quality while also reducing ownership and diversity of expression \cite{LiLiangPengYin2024ValueBenefitsConcerns, DhillonEtAl2024ScaffoldingCoWriting}. Studies of AI-supported writing show that writers care about authenticity, control, and the social meaning of AI use \cite{Gero2023SocialDynamics, Yoon2017Voice}. Questions of ownership become even sharper when AI contributes substantively to wording or ideas \cite{HeHoudeWeisz2025Attribution}. For revision interfaces, the design challenge is therefore not only to improve drafts, but also to support calibrated reliance on AI suggestions while helping writers maintain authorship and preserve their own voice \cite{LiLiangPengYin2024ValueBenefitsConcerns, Gero2023SocialDynamics, HeHoudeWeisz2025Attribution}.

Argumentative writing quality depends on coordinating claims, evidence, counterclaims, and rebuttals rather than simply producing grammatically correct sentences \cite{CrossleyTianWan2022ArgumentationFeatures,Yasuda2023ConstructArgument}. Existing argument visualizations largely help writers see what argumentative components are present and how they are related. They give less support for seeing how effectively those components function within the argument \cite{CrossleyTianWan2022ArgumentationFeatures,Chuang2022ArgumentStructure}. These structural relationships are difficult to infer from textual comments alone. For example, a list of feedback cannot easily reveal how a missing counterclaim weakens a central claim, how insufficient evidence undermines supporting reasons, or how distant argumentative connections reduce coherence. Interactive visual representations can externalize argumentative relationships \cite{Purwanto2025VisualFeedback,Zou2025VisualisedGenAI}. Revisage extends this approach by also representing the effectiveness of individual elements.

Prior HCI research has used argument visualizations to externalize argumentative structure and support planning and revision, including Toulmin-inspired systems such as VISAR \cite{ZhangGaoDhaliwalLi2023VISAR}. However, these representations primarily emphasize the presence and organization of argumentative components. The Crossley Argumentation Framework offers a complementary perspective by modeling the effectiveness of argumentative elements and their hierarchical relationships in relation to essay quality \cite{CrossleyTianWan2022ArgumentationFeatures}, \rebrep{dimensions not captured in Toulmin's model}{which Toulmin's model does not cover, since it identifies the role of each part of an argument but not how well that part works} \cite{hitchcock2006arguing}. \rebadd{Crossley's scheme uses elements close to Toulmin's but also rates each element's effectiveness, and it has been applied to more than 25,000 student essays \cite{Crossley2024PERSUADE2}.} Building on this distinction, we therefore ask whether incorporating effectiveness into an interactive argument visualization can help writers diagnose and prioritize revision targets, rather than merely inspect the structure of their arguments.


Identifying a revision target, however, does not determine the form or timing of AI intervention. Although direct content generation can increase productivity and confidence, it can also diminish writers’ sense of accountability and the diversity of their writing~\cite{LiLiangPengYin2024ValueBenefitsConcerns}. Friction and Synthia demonstrate that structured interfaces can support the interpretive work of revision by scaffolding reflection, feedback sensemaking, and exploration of alternatives~\cite{ZhangEtAl2025Friction,ZhangEtAl2025Synthia}; however, they do not isolate how the explicitness and timing of corrective assistance shape revision once a specific weakness has been diagnosed. This gap matters for authorship: Authorship Drift found that declining self-efficacy was associated with greater reliance on direct-edit requests and lower actual and perceived authorship~\cite{park2026authorship}. The open problem, therefore, is not simply whether to provide AI feedback, but how to calibrate its explicitness and timing—when a diagnostic cue is sufficient, when a reflective hint is warranted~\cite{li2025visualcodemooc}, and when a direct correction should be revealed.

These research gaps motivate two complementary research questions:

\begin{enumerate}[label=\textbf{[RQ\arabic*]}]
    \item How do writers use an effectiveness-aware Crossley argument diagram to diagnose and prioritize argumentative problems during revision?

    \item How does progressively disclosed feedback, compared with immediate feedback, affect writers' calibrated reliance on AI, authorship, and preservation of authorial voice?
    
\end{enumerate}


We developed \textbf{\textit{Revisage Analytics}}, an intelligent writing interface that combines an effectiveness-aware Crossley argument diagram with progressively disclosed AI feedback. The diagram represents argumentative structure together with color-coded effectiveness cues, while the feedback mechanism allows writers to reveal increasingly explicit assistance on demand. We evaluated the design through a mixed-methods study combining a randomized comparison of Immediate versus Staged Feedback with interaction-log analysis and stimulated-recall interviews.

This paper makes three contributions:

\begin{itemize}
    \item \textit{Revisage Analytics}, an intelligent writing interface that operationalizes argumentative effectiveness as an interactive, color-coded Crossley diagram and combines it with progressively disclosed AI feedback.
    
    \item Mixed-methods empirical evidence characterizing how writers use effectiveness-aware argument visualization to diagnose and prioritize revision, alongside evidence that staged feedback is associated with greater calibrated reliance, perceived authorship, and preservation of voice than immediate direct feedback.

    \item The revision-by-escalation framework, a mixed-initiative interaction paradigm that separates identifying what needs revision from deciding how much AI help to reveal. Revisage Analytics instantiates this paradigm by coupling an effectiveness-aware Crossley argument diagram with writer-invoked escalation from location cues, to indirect hints, to optional direct corrections with explanations and justifications.
\end{itemize}

\section{Related Work}
\subsection{Visualizing Argument Structure for Writing Revision}

Argumentative writing requires writers to coordinate claims, evidence, counterclaims, and rebuttals into a coherent structure rather than simply producing grammatically correct sentences. Early writing revision tools primarily relied on visual cues such as highlighting and color coding to increase learners' noticing of rhetorical functions, grammatical forms, and writing errors \cite{ferris2006does,bitchener2008value,Banaruee01012018}. Although these techniques made individual issues easier to identify, they provided limited support for understanding how argumentative ideas relate across an essay.

To better support reasoning, researchers introduced argument maps and other diagrammatic representations that externalize argumentative relationships. By making connections among argumentative components explicit, these visualizations help learners identify missing elements, logical gaps, and weak links while supporting planning and reflective revision \cite{ReedWaltonMacagno2007ArgumentDiagramming}.

\rebrep{Many argument visualization systems}{Argument visualization tools such as VISAR \cite{ZhangGaoDhaliwalLi2023VISAR}} build upon Toulmin's model of argumentation, which decomposes arguments into rhetorical roles such as claims, evidence, warrants, and rebuttals \cite{hitchcock2006arguing}. This representation provides an intuitive way to organize arguments and has influenced HCI systems designed to support writing. For example, VISAR combines Toulmin-inspired argument visualization with synchronized text editing, visual programming, and rapid draft prototyping to help writers plan and develop argumentative ideas \cite{ZhangGaoDhaliwalLi2023VISAR}. While effective for planning and ideation, these approaches primarily emphasize the presence and organization of argumentative components rather than how effectively those components contribute to overall argument quality.

More recently, educational NLP research has proposed the Crossley Argumentation Framework, which views argumentative quality differently. Rather than evaluating only whether argumentative elements are present, Crossley models essay quality through the hierarchical relationships among claims, evidence, counterclaims, rebuttals, and their relative effectiveness in supporting persuasive reasoning \cite{Crossley2024PERSUADE2,crossley2016development,CrossleyTianWan2022ArgumentationFeatures}. Higher-quality essays are therefore characterized not simply by containing more argumentative components, but by how effectively those components work together to form a coherent argument \cite{CrossleyTianWan2022ArgumentationFeatures}.

Despite growing interest in visual support for argumentative writing, existing HCI systems have rarely incorporated argument-quality frameworks such as Crossley into their interface design. As a result, current visualizations help writers organize argumentative structure but provide limited support for diagnosing the effectiveness of individual argumentative elements during revision. This gap motivates visual feedback that represents both argumentative structure and element effectiveness to better support reflective revision.

\begin{figure*}[t]
  \centering
  \includegraphics[width=\textwidth]{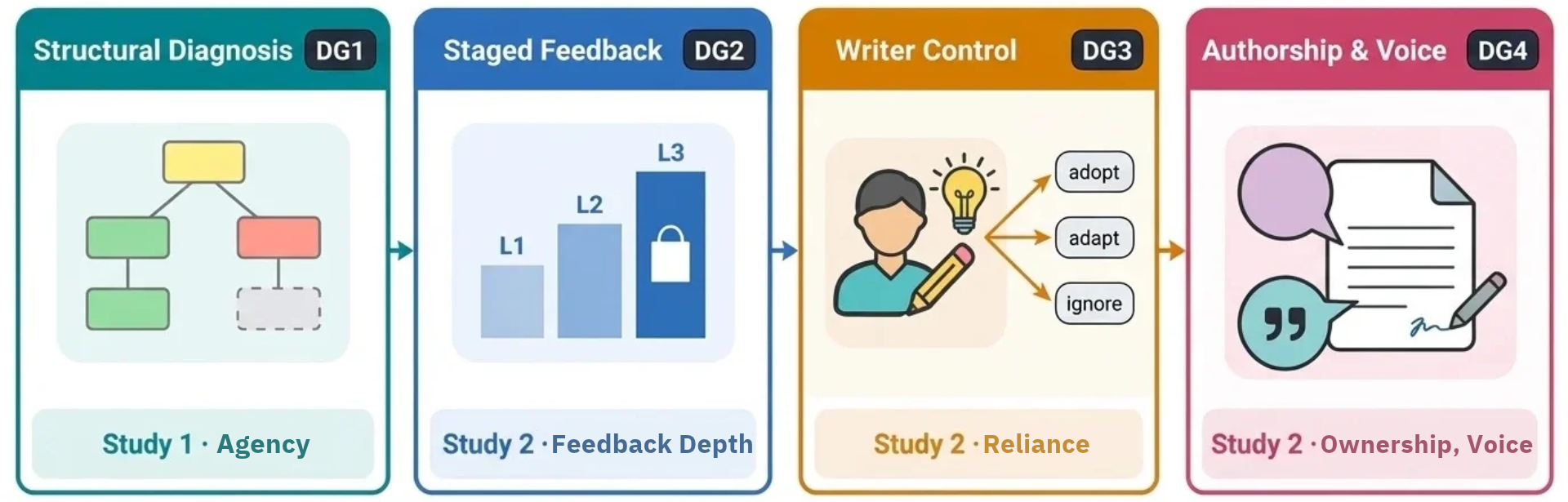}
  \Description{Four colored tiles connected left to right by arrows. DG1 Structural Diagnosis: a small argument diagram with yellow, green, red, and dashed grey nodes; evaluated in Study 1 through agency. DG2 Staged Feedback: three rising bars labelled L1, L2, L3, with a lock on L3; evaluated in Study 2 through feedback depth. DG3 Writer Control: a writer with a pencil and a light bulb, with arrows to adopt, adapt, or ignore; evaluated in Study 2 through reliance. DG4 Authorship and Voice: a written page with a pen and two speech bubbles, one with a quotation mark; evaluated in Study 2 through ownership and voice.}
  \caption{\rebdel{\textbf{System workflow and design framework.} The top pipeline illustrates the 5-step user journey from draft ingestion to final output. The dashed feedback line indicates continuous iteration through the Crossley argument diagram. The lower panels explicitly map system interactions to our four design goals: argument structure mapping (DG1), staged feedback disclosure (DG2), learner agency over AI interventions (DG3), and student voice preservation (DG4).}
  \rebadd{\textbf{Design goals of Revisage Analytics.} The effectiveness-aware Crossley diagram supports structural diagnosis (DG1), examined through learner agency in Study~1. Staged feedback (DG2), writer control over AI assistance (DG3), and students' authorship and writing voice (DG4) are examined in Study~2 through feedback-depth indicators, calibrated reliance, ownership/authorship, and voice preservation.}}
  \label{fig:design-goals}  
\end{figure*}

\subsection{From Direct Correction to Writer-Controlled Feedback Generation}

Research on automated writing evaluation (AWE) has evolved from building scalable scoring and feedback engines to examining how learners interpret and act on feedback. Early classroom deployments demonstrated that AWE systems must be integrated and mediated within authentic writing instruction to be effective \cite{Stevenson2016CriticalInterpretativeSynthesis}. Furthermore, engagement with AWE is shaped by digital literacy, indicating that a writer's ability to evaluate, trust, and strategically use automated feedback is inherently an interactional concern \cite{ZhangHyland2025DigitalLiteracyAWE}.

Building on this trajectory, recent HCI research has increasingly treated writing support as an interface problem, exploring how progressive disclosure, reflection, and controlled suggestion timing shape the revision process. For instance, CoAuthor (2022) revealed AI collaboration as an active process of requesting, rejecting, and repurposing candidate text through on-demand suggestions \cite{LeeLiangYang2022CoAuthor}. ABScribe (2024) addressed revision as variation management, enabling writers to generate, organize, and compare multiple candidate phrasings within a structured workspace \cite{RezaEtAl2024ABScribe}. Similarly, Script\&Shift argued for layered workflows where structural organization and content development are interleaved rather than collapsed into a single prompting channel \cite{SiddiquiPeaSubramonyam2025ScriptShift}.

More recently, systems have explicitly centered on delayed or reflective feedback to introduce beneficial "friction" into the writing process. Friction (2025) uses LLM assistance to help novice writers translate critique into actionable changes through a staged cycle of interpretation, planning, and iterative rewriting \cite{ZhangEtAl2025Friction}. Synthia (2025) extended this approach by visually synthesizing the feedback itself, helping writers interpret and cluster multiple comments to support higher-level revision strategies \cite{ZhangEtAl2025Synthia}. \rebadd{The timing of a suggestion matters because suggestions prime writers: an early suggestion can shift the ideas and phrasing a writer goes on to use \cite{Bhat2023NextPhrase, JakeschEtAl2023OpinionatedLMs}, and imposing structure too early can cause premature formalization \cite{Prante2002IdeaFinding}.}

Despite these advancements, a critical research gap remains. While prior systems successfully clarify plans, summarize comments, or offer text alternatives, they lack designs that connect structural argumentation quality with staged, writer-controlled corrective feedback. Existing tools rarely define a single interaction logic that bridges the diagnosis of argumentative weakness with the progressive disclosure of feedback in a way that preserves writer agency.

\subsection{Reliance, Authorship, and Voice in Human-AI Co-Writing}

A growing body of HCI research on human-AI co-writing has focused on how much writers should rely on AI, whether they still feel ownership over the text, and whether AI support aligns with their values. Jakesch et al. (2023) showed that opinionated language-model suggestions can shift both what users write and what they later believe \cite{JakeschEtAl2023OpinionatedLMs}. Li et al. (2024) found that people worry that direct content generation can reduce accountability and diversity~\cite{LiLiangPengYin2024ValueBenefitsConcerns}. Dhillon et al. (2024) found a U-shaped relationship between the amount of scaffolding and co-writing outcomes: some support improved writing quality, but too much could reduce writers’ sense of ownership~\cite{DhillonEtAl2024ScaffoldingCoWriting}. \rebrep{Kadoma et al. (2024) showed that stylistic}{Stylistic} bias in AI suggestions can make co-writing feel less like one’s own work~\cite{KadomaEtAl2024InclusionControlOwnership}. He et al. (2025) found that people assign AI less credit than human partners for equivalent contributions~\cite{HeHoudeWeisz2025Attribution}. \rebrep{Agarwal et al. (2025) showed that AI}{Similarly, AI} suggestions can push writing toward Western norms, reducing value alignment \cite{AgarwalNaamanVashistha2025HomogenizeWriting}. \rebrep{Hwang et al. (2025) showed that writers}{Writers} \rebadd{also} care less about a strict human-versus-AI boundary than about whether the process still lets them preserve an authentic voice~\cite{HwangEtAl2025Authenticity}. Qin et al. (2026) showed that personalization encourages users to write in ways that mainly serve the AI, which can weaken autonomy and ownership~\cite{QinEtAl2026AIPersonalizationParadox}.

Informed by this literature, Revisage treats calibrated reliance on AI as a key design goal. The aim is not for writers to accept as much feedback as possible, but to help them decide when to use it, adapt it, or reject it for clear reasons. This work also examines how AI support can improve revision quality while still \rebrep{preserve}{preserving} their voice, and feel that the work remains their own.

Recent work increasingly distinguishes process-oriented writing support from direct text generation. Writor operationalizes writing-center pedagogy through non-directive, dialogic feedback that supports goal setting and revision without producing copy-ready prose~\cite{liu2026crafting}. Motivating this shift, Authorship Drift finds that declining self-efficacy during LLM-assisted writing is associated with greater reliance on direct-edit prompts and lower actual and perceived authorship~\cite{park2026authorship}. Revisage advances this line of work by coupling an effectiveness-aware argument diagram with writer-controlled escalation—from location cues, through reflective hints, to optional direct corrections—to limit reliance and to preserve authorship.

\section{Revisage Analytics}

\subsection{Design Goals}

Prior work suggests that argumentative revision support must address both the structure of the argument and the interactional conditions under which writers engage with AI feedback. The framing also suggests that support for revision must preserve the writer’s role in interpreting and acting on feedback. Accordingly, we derive the following four design goals to operationalize these concerns into concrete interface requirements for Revisage Analytics, as summarized in Figure~\ref{fig:design-goals}.

\begin{enumerate}[label=\textbf{[DG\arabic*]}]
\item \textbf{Support structural diagnosis through effectiveness-aware argument visualization.}
A major challenge in argumentative writing is that students often cannot easily see how the parts of an argument relate to one another. Missing evidence, weak rebuttals, or poorly supported claims may be present in the text, but not obvious during revision. Revisage therefore externalizes argumentative structure through an effectiveness-aware Crossley diagram that visualizes both argumentative relationships and the relative effectiveness of each element. This gives writers a structural overview of the draft before they encounter detailed corrective feedback.

\item \textbf{Separate problem diagnosis from AI correction through staged feedback.}
Rather than presenting AI-generated revisions immediately, Revisage stages feedback across multiple levels so that writers first identify structural problems, then interpret revision hints, and only afterwards choose whether to reveal direct corrections. By pacing the release of AI assistance, the system encourages writers to diagnose and reflect on argumentative weaknesses before consulting AI-generated revisions, reducing opportunities for uncritical acceptance while preserving timely access to corrective guidance \cite{winstone2017useful,ZhangEtAl2025Friction,ZhangEtAl2025Synthia}.

\item \textbf{Preserve writer control over AI assistance.}
Because direct AI corrections can encourage passive uptake, the system is designed so that feedback never replaces the writer’s role in decision-making. Revisage does not automatically apply suggestions or force a single revision path. Instead, writers choose which nodes to inspect, whether to reveal more detailed feedback, and whether to ignore, adapt, or adopt a suggestion. The goal is to keep revision writer-directed rather than system-directed.

\item \textbf{Preserve students’ sense of authorship and writing voice.}
In educational writing contexts, improvement alone is not enough if students feel that the final essay no longer sounds like their own work. Revisage therefore treats authorship as an interaction outcome, not just a byproduct of text quality. Since all suggestions are optional, revealed on demand, and require writer action to incorporate, students remain responsible for shaping the final wording and argument.

\end{enumerate}

\begin{figure*}[t]
  \centering
  \includegraphics[width=\textwidth]{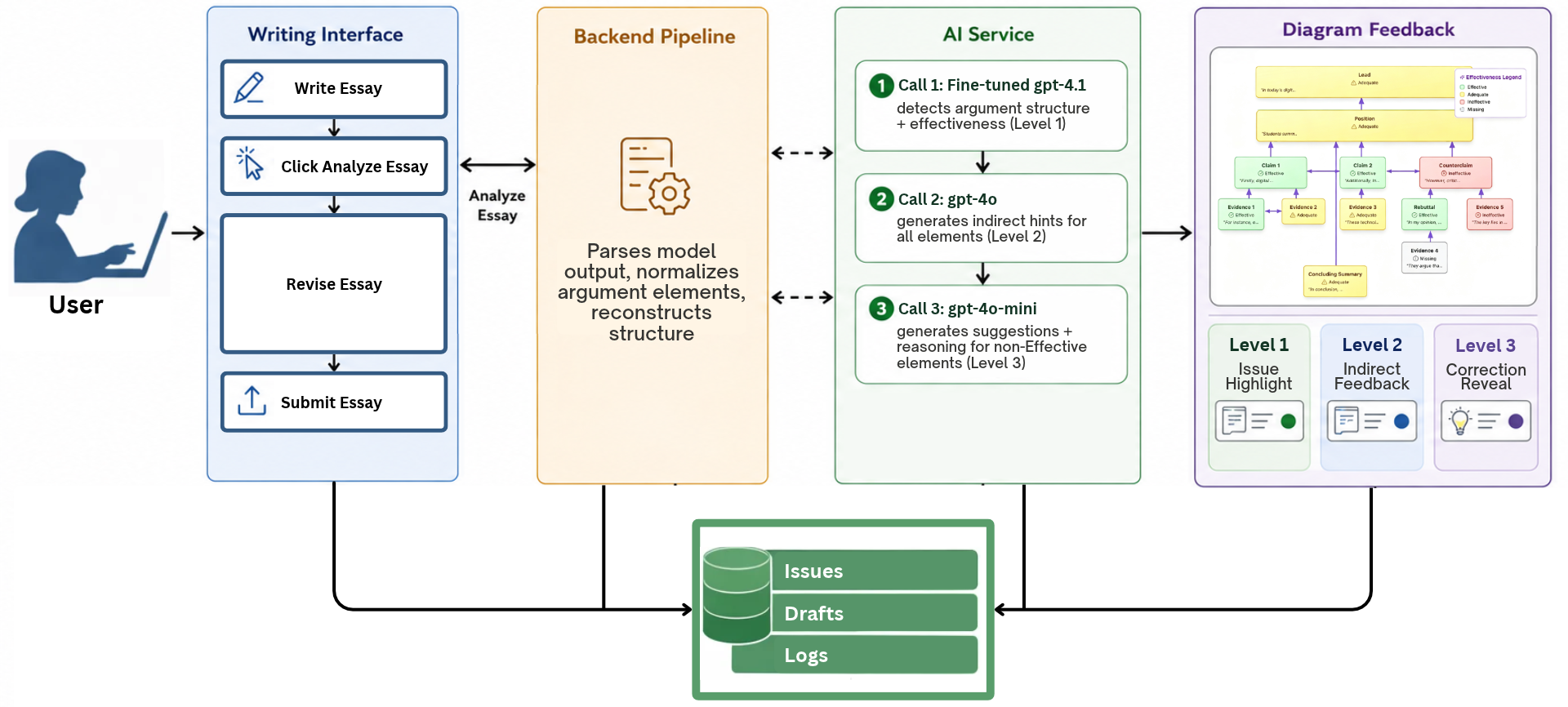}
  \Description{System architecture of Revisage Analytics, shown left to right. A user writes an essay in the Writing Interface, which supports writing the essay, clicking Analyze Essay, viewing staged feedback across three levels, revising, and submitting. Clicking Analyze Essay sends a single request to the Backend Pipeline, which parses the model's output, normalizes argument elements, and reconstructs their structure. The Backend Pipeline makes sequential round-trip calls to the AI Service: a fine-tuned model detects argument structure and effectiveness for Level 1, a gpt-4o call generates indirect hints for all elements for Level 2, and a gpt-4o-mini call generates suggested corrections and reasoning for non-Effective elements for Level 3. The results are rendered in the Diagram Feedback panel as an interactive, color-coded argument diagram alongside the three-level Multilevel Feedback panel showing Level 1 Issue Highlight, Level 2 Indirect Feedback, and Level 3 Correction Reveal. User interactions and data from the Writing Interface, Backend Pipeline, and Diagram Feedback are logged to Logging and Storage, which records issues, drafts, and logs.}
  \caption{\textbf{System architecture of Revisage Analytics.} An \textit{Analyze Essay} request from the writing interface triggers a backend pipeline that parses, normalizes, and reconstructs the essay's argumentative structure while chaining three sequential calls to the AI service: a fine-tuned model that detects argumentative elements and effectiveness (Level 1), a call that generates indirect hints for every element (Level 2), and a call that generates suggested corrections and reasoning for non-Effective elements (Level 3). The resulting analysis is rendered as an interactive, effectiveness-coded argument diagram alongside the three-level Staged Feedback panel. User interactions, including node clicks and feedback reveals, are logged together with issues and draft snapshots, enabling analysis of revision behavior.}
  \label{fig:system-image}
\end{figure*}

\rebdel{These design goals directly inform the system architecture and interaction design of Revisage Analytics (see Figure\ \mbox{\ref{fig:system-image}}).}

\subsection{Effectiveness-Aware Crossley Diagram}

The argument diagram is implemented as a React component within a Next.js web application. It transforms a student’s essay into an interactive representation of its argument structure. The backend orchestrates calls to the language model for both argument structure detection and feedback generation before returning a unified analysis result (see Appendix~\ref{sec:appendix_system_latency} for \rebrep{complete latency benchmarks and response time breakdowns}{the estimated response time}).

Argument elements and their effectiveness are detected using a fine-tuned language model (\texttt{gpt-4.1-2025-04-14}). The model was fine-tuned on 780 annotated essays, covering six prompts at CEFR A2–B2 levels. Each essay was annotated with argumentative elements and effectiveness labels. Each element was assigned one of three effectiveness labels: \textit{effective}, \textit{adequate}, or \textit{ineffective} (see Appendix~\ref{sec:appendix_finetuning_dataset} for dataset composition, annotation protocol, and fine-tuning validation metrics).

The model produces structured XML output encoding element types, effectiveness, and text spans. The backend parses this output, normalizes it, and attaches metadata required for visualization.  Because model outputs are not guaranteed to be structurally consistent (e.g., missing identifiers, duplicated elements, or reordered spans), a normalization step is required before rendering.

Normalization occurs in two stages: a regex-based parser first extracts tagged elements and maps model-specific codes (e.g., \texttt{C1}, \texttt{D1}, \texttt{CT1}) to standard roles such as claim, evidence, and counterclaim. For each match, it extracts the effectiveness label, identifiers (e.g., \texttt{id}, \texttt{parentClaimId}), and the associated text span. In the second stage, the parsed elements are mapped into a fixed schema used by the diagram. 

The schema enforces a fixed structure (lead, position, two claim-evidence pairs, counterclaim, rebuttal, conclusion) to align with the Crossley argument diagram and ensure consistent visualization across essays. This fixed structure allows students to compare different parts of their argument at a glance, making gaps or imbalances easier to identify during revision. When an essay is missing a structural element, the diagram fills that slot with a placeholder node ("Missing") so the layout remains complete.

On the frontend, each element is rendered as a node with color indicators of effectiveness. Text spans are aligned to the essay using regex-based matching on normalized substrings, which provides robust alignment for short argumentative units. This alignment links each node to its corresponding text span, so selecting a node highlights the sentence and updates the feedback panel at the same time.

Each interaction is logged as a structured event (\texttt{eventType: "level\_viewed"}, \texttt{source: "crossley\_diagram\_click"}) and sent to \texttt{/api/interaction-log}, along with element metadata. These logs allow us to analyze which parts of the argument students attend to during revision.

\subsection{Staged Feedback}

As shown in Figure~\ref{fig:system-image}, feedback is delivered through a three-level interaction model in which detailed corrections are only revealed upon user action. Selecting \texttt{Analyze Essay} issues a single request to the backend, which internally chains three sequential model calls~\cite{WuEtAl2022AIChains}—detecting argumentative elements and effectiveness, generating indirect feedback for every element, and generating suggested corrections with reasoning for elements that are not already Effective—before returning a unified result (Appendix~\ref{sec:appendix_inference_pipeline}). All feedback content is therefore already generated by the time the diagram is first rendered, even though it comes from multiple chained model calls rather than a single one.

\textbf{Level 1.} After analysis, the argument diagram provides a structural overview of the essay, with each element color-coded by effectiveness.

\textbf{Level 2.} Selecting a node displays a feedback card with issue descriptions and revision hints, encouraging users to reflect and revise before seeing a direct correction.

\textbf{Level 3.} Direct corrections are hidden by default and are only revealed when the user clicks the \texttt{Show Correction} button. A \texttt{showCorrections} state controls whether the suggested revision and its explanation are rendered. Until this action is taken, the correction remains present in the system but not visible in the interface. 

The system records user interactions throughout the process. When issues are first detected, the corresponding elements are logged, and later actions—such as viewing hints or revealing corrections—are also tracked. This allows us to see which parts of the argument users focus on and how they use different levels of feedback during revision.

\subsection{Integrating Structural Diagnosis and Staged Feedback}

Revisage combines structural diagnosis and staged feedback to support writer-directed revision. The effectiveness-aware Crossley diagram helps writers identify \textit{where} revision may be needed by making argumentative structure and effectiveness visible, while staged feedback controls \textit{how much} AI assistance is revealed after a writer selects an element. This creates a progression from structural diagnosis to interpretive guidance and, when requested, direct correction, without requiring writers to follow a fixed revision path.

The two mechanisms therefore provide complementary forms of control: the diagram supports attention allocation, while staged feedback regulates access to increasingly explicit assistance. Because all feedback is generated during the initial analysis but revealed through subsequent user actions, the system can record how writers move from inspecting argumentative elements to seeking, adapting, or bypassing AI suggestions. This integration allows Revisage to support revision while keeping decisions about both \textit{what to revise} and \textit{when to seek further assistance} with the writer.

\begin{figure*}[t]
  \includegraphics[width=\textwidth]{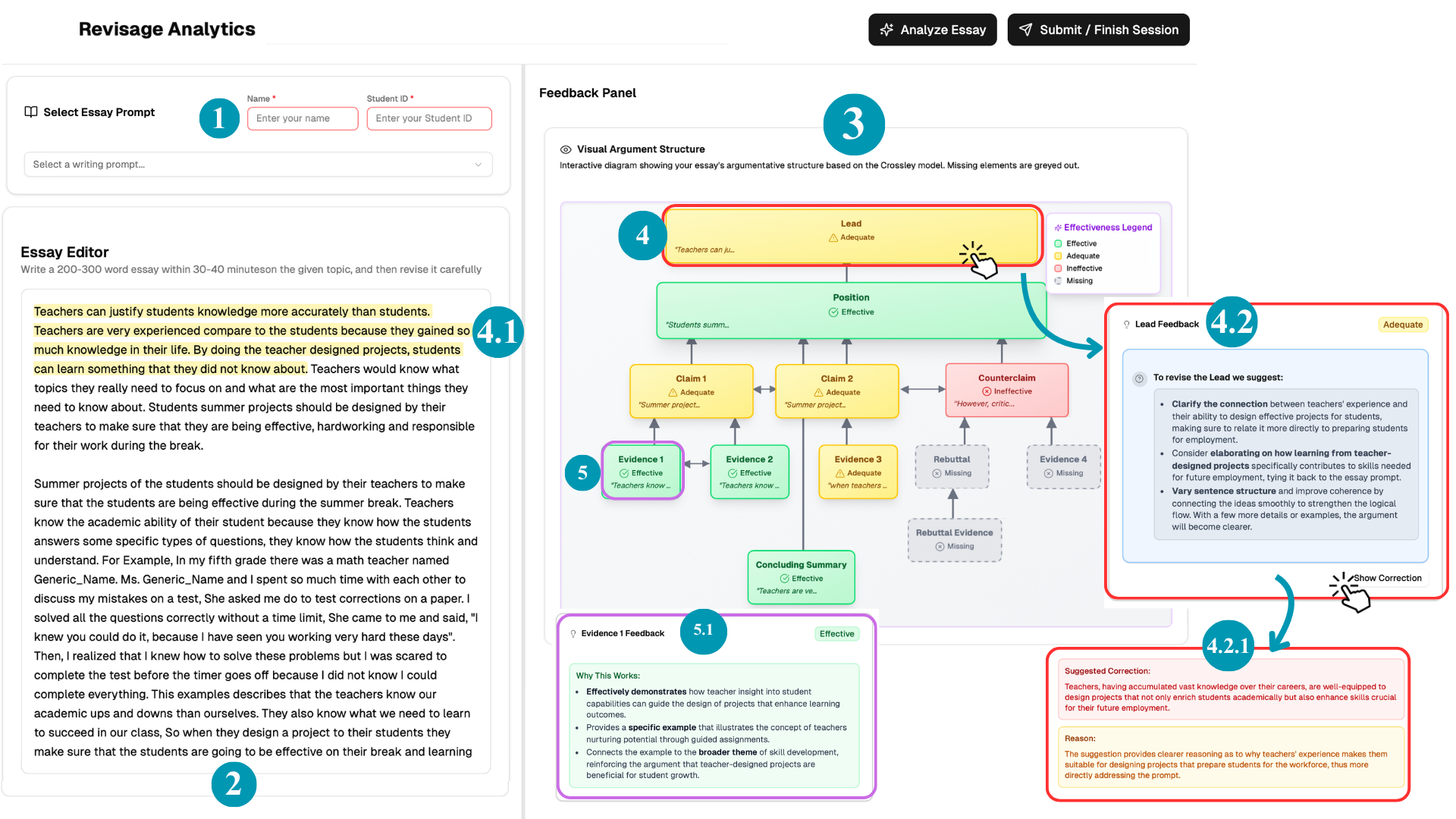}
  \caption{\textbf{The main interface of Revisage Analytics.} Users enter their information and select a writing prompt (\cnum{1}), then write essays in the Essay Editor (\cnum{2}). The Feedback Panel (\cnum{3}) shows a color-coded argument diagram. Clicking the Lead node (\cnum{4}) highlights the corresponding sentence in the essay (\cnum{4.1}) and opens the Lead Feedback panel with revision suggestions (\cnum{4.2}); clicking ``Show Correction'' within this panel reveals a revised lead example with rationale (\cnum{4.2.1}). Clicking an evidence node (\cnum{5}) opens a panel explaining why that evidence is effective (\cnum{5.1}).}
  \Description{Main interface of Revisage Analytics. The left side has a prompt selector (1) and an essay editor (2). The right side has a feedback panel (3) showing a color-coded argument diagram. Selecting the Lead node (4) highlights its sentence in the essay (4.1) and opens a Lead Feedback card with revision suggestions (4.2); clicking Show Correction reveals a revised lead with a rationale (4.2.1). Selecting an evidence node (5) opens a card explaining why that evidence is effective (5.1).}  \label{fig:system-figure}
\end{figure*}

\subsection{User Scenario}

To illustrate Revisage Analytics’ workflow, we present an imagined scenario in which Mei, a first-year university student, uses the system to revise an essay on whether students' summer projects should be designed by their teachers (see Figure~\ref{fig:system-figure}). After selecting a prompt in the interface \cnum{1}, Mei drafts her essay in the Essay Editor \cnum{2}. Once finished, she clicks \emph{Analyze Essay}, which processes the text and opens a Feedback Panel \cnum{3} that visualizes her argument structure. Each node is color-coded by effectiveness, making strengths and weaknesses immediately visible. 

Curious about her performance, Mei first examines a yellow (“adequate”) node \cnum{4}. This opens a \itshape Suggestions \upshape  card \cnum{4.2} with reflective hints that guide her to rethink her reasoning before any correction is shown. She revises her text independently based on these prompts. She then clicks a green (“effective”) node \cnum{5} to review a stronger part of her argument. A \itshape Why This Works \upshape  card \cnum{5.1} explains why the argument is strong, helping her recognize patterns she can apply elsewhere in her essay. She uses this example to further refine weaker sections.

After revising, Mei feels she needs a clarification. She then chooses to reveal a full correction and explanation for a selected element (\cnum{4.2.1}). She compares the suggested revision with her own, using it as a reference rather than a replacement. She may revisit the diagram to inspect other nodes and repeat this process across multiple elements. Through this process, Mei iteratively navigates between the diagram and the text, using feedback revealed in stages to guide her revisions while maintaining control over the final content. Over time, this interaction helps Mei use stronger parts of her essay as references when improving weaker ones, rather than relying on isolated corrections. At each step, she decides whether to revise on her own or consult the system’s suggestion, shaping the final text through her own judgment.

We evaluated Revisage through a mixed-methods study that integrated a randomized controlled comparison, interaction log analysis, stimulated-recall interviews, and expert linguistic review. The quantitative strand estimated between-condition differences in self-reported and behavioral outcomes, while the qualitative strand examined how writers interpreted and acted on diagram cues and staged feedback during revision. We integrated these strands at the interpretation stage to explain not only whether the interface changed outcomes, but also how its interaction design shaped revision processes \mbox{\cite{dempsey2010stimulated, Fetters2013AchievingIntegration, Fetters2022JointDisplays}}.

\section{User Study Overview}
To evaluate Revisage Analytics, we conducted a mixed-methods user study addressing two research questions. RQ1 examines how writers interacted with the effectiveness-aware Crossley argument diagram and how the visualization supported diagnosis and learner agency during revision. RQ2 examines how the delivery of textual feedback---immediate direct feedback versus staged feedback---affected calibrated reliance on AI, authorship, and preservation of voice.

Both conditions used the same argument diagram and analysis pipeline, including element detection, effectiveness labels, and AI-generated corrections. Accordingly, the RQ1 analysis pooled participants across conditions to characterize their use of the shared diagnostic representation. By contrast, RQ2 compared outcomes by assigned condition, with the experimental manipulation limited to whether a generated correction was shown immediately or only after a \rebdel{location cue and }reflective hint.

The study protocol was approved by the institutional review board. Participation was voluntary and uncompensated, and both the quantitative and qualitative components were conducted under the approved protocol. Participant demographics, recruitment procedures, compensation, exclusion criteria, and additional study materials are provided in Appendix~\ref{sec:appendix_demographics}.

\section{Study 1: Effectiveness-Aware Crossley Argument Diagram and Learner Agency}\label{sec:study1}

Study 1 examines how writers used Revisage's effectiveness-aware Crossley argument diagram to diagnose and prioritize revisions. The diagram represents argumentative components and their relationships, while color-coded effectiveness cues highlight missing or underdeveloped elements. We investigate how writers used this representation to identify and prioritize areas for revision.

\subsection{Participants}\label{sec:study1_participants}

We evaluated the Crossley Diagram using both quantitative and qualitative data. The quantitative component involved 80 first-year undergraduate \rebadd{English-as-a-second-language (}ESL\rebadd{)} students who completed an argumentative writing task using Revisage Analytics. Of the 80 participants, 71 completed the post-session questionnaire and are included in the diagram-focused analyses reported below.

To understand how writers interpreted and interacted with the diagram during revision, we also conducted stimulated-recall interviews with 12 university students. Participants completed the writing-and-revision task while screen activity and interaction logs were recorded, followed by interviews discussing their revision decisions. Throughout the qualitative findings, stimulated-recall participants are identified as P1--P12. The qualitative sample was analyzed separately from the randomized controlled study because its goal was not condition comparison, but interpretation of how participants understood and acted on the system's cues during revision.

\subsection{Experiment \& Methodology}

Study 1 combined three complementary sources of evidence: interaction logs, post-session questionnaires, and stimulated-recall interviews. This combination allowed us to assess both measurable outcomes and the revision processes through which participants interacted with the effectiveness-aware Crossley diagram.

\subsubsection{Quantitative Setup}

All participants interacted with the same effectiveness-aware Crossley argument diagram; the interface conditions differed only in how textual feedback was delivered. For RQ1, we pooled participants across conditions and examined questionnaire responses and interaction logs to characterize how writers used the diagram during revision. We retained the between-condition comparison of agency ratings as a secondary analysis to examine whether feedback delivery was associated with differences in perceived agency.

Learner agency was assessed through self-reported control over revision decisions. Interaction logs were analyzed descriptively to characterize revision behavior, including which argument elements writers inspected, revisited, and revised before or after accessing textual feedback.

\subsubsection{Qualitative Setup}

This study investigated how learners interpreted and acted on the diagram during revision. The 12 university students completed a two-stage task consisting of drafting an argumentative essay of 150–200 words and then revising that essay with the system. During the session, we collected draft and revised essays, interaction logs, and screen recordings. After the task, participants completed semi-structured stimulated-recall interviews in which they reviewed selected moments from their own session and explained their revision decisions \cite{dempsey2010stimulated}.

Revision episodes were coded for argumentative revision actions and learner agency. Two raters independently coded the data, resolved disagreements through discussion, and assessed inter-rater reliability using Cohen's $\kappa$, a standard statistic for agreement on nominal categories \rebrep{(Cohen, 1960)}{\cite{Cohen1960Kappa}}. Agreement was high for argumentative revision (\rebrep{\mbox{$89\%, \kappa = .8190$}}{$84.9\%, \kappa = .75$}), learner agency (\rebrep{\mbox{$91.9\%, \kappa = .8475$}}{$93.5\%, \kappa = .88$}), and calibrated reliance (\rebrep{\mbox{$91.3\%, \kappa = .8715$}}{$91.3\%, \kappa = .87$}). Appendix~\ref{sec:appendix_irr} provides the calculation details, Appendix~\ref{sec:appendix_interview_guide} the stimulated-recall interview guide, and Appendix~\ref{sec:appendix_codebook} the full codebook.

A representative coded episode is shown below:
\begin{quote}
\texttt{P1 | 7:39 | A1 Add | B1 Pause $\ge$ 3 s | C2 Calibrated acceptance | The student paused and then incorporated the feedback into their writing.}
\end{quote}

\subsubsection{Interaction Log Analysis}

Interaction logs were analyzed to characterize how writers navigated the effectiveness-aware Crossley diagram during revision. We focused on two observable interaction patterns: \textit{non-linear navigation} and \textit{substantive revisiting}. These measures capture how writers selected and returned to different argumentative elements, complementing the questionnaire measure of perceived agency and the stimulated-recall accounts of revision decisions.

For non-linear navigation, we recorded the order in which writers engaged with argumentative elements and compared it with their fixed display order in the diagram. For essays with at least two engaged elements, we classified an interaction sequence as non-sequential when writers deviated from the diagram's displayed order. This analysis characterizes whether writers followed a single top-to-bottom path or navigated between elements according to their own interaction sequence.

We also examined revisiting behavior. A revisit was defined as a subsequent interaction with a previously engaged argumentative element after either a gap of at least 60 seconds or an intervening edit. This criterion was used to distinguish substantive returns from rapid repeated clicks or other potential interaction noise.

Because interaction logs capture observable actions rather than participants' internal perceptions or intentions, we did not treat non-linear navigation or revisiting as direct measures of learner agency. Instead, these measures provide descriptive evidence of how writers navigated and returned to elements in the diagram. They were interpreted alongside self-reported agency and stimulated-recall accounts to provide complementary evidence about writers' perceived and enacted control during revision.

\subsection{Results}

\subsubsection{Questionnaire}

\begin{figure}[t]
  \centering
  \includegraphics[width=\columnwidth]{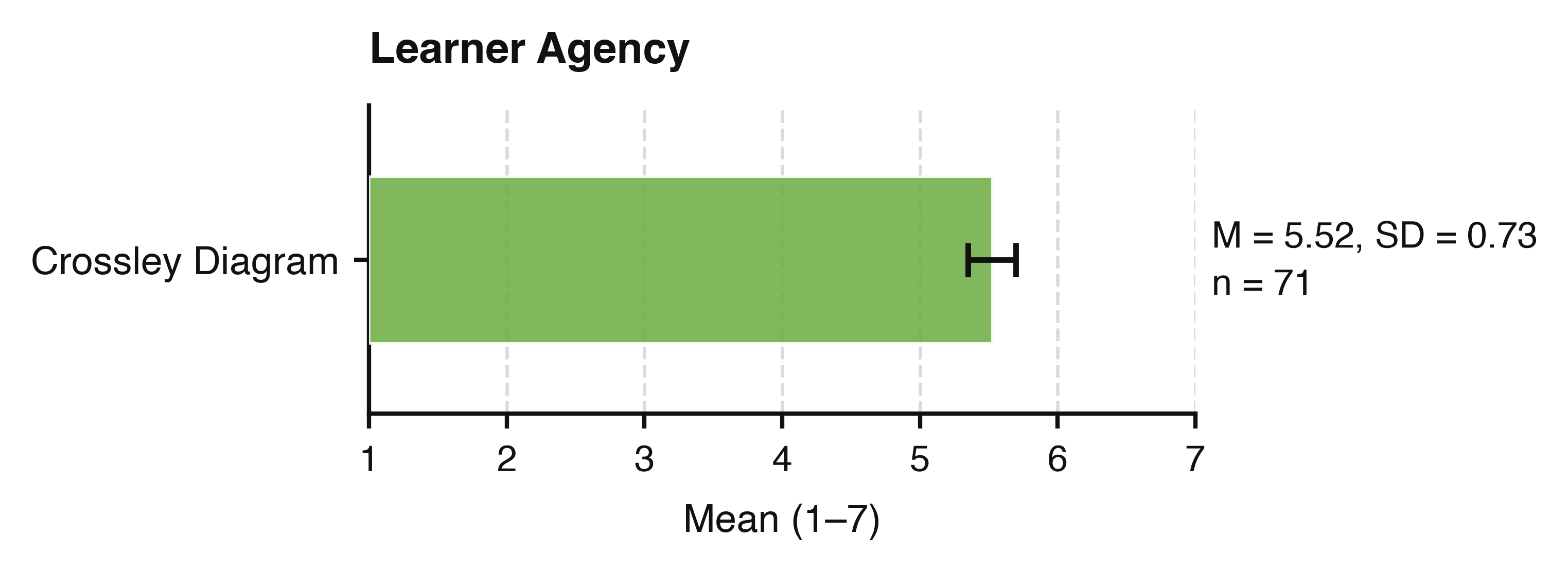}
  \Description{A single horizontal bar showing participants' mean learner agency rating after interacting with the effectiveness-aware Crossley argument diagram, on a 1 to 7 scale. The bar represents the pooled sample of 71 participants (M = 5.52, SD = 0.73), with a 95\% confidence interval.}
  \caption{\textbf{Participant ratings of learner agency after interacting with the effectiveness-aware Crossley argument diagram.} Ratings summarize perceived agency on a 7-point Likert scale across the pooled sample ($N=71$). The mean agency rating was 5.52\rebrep{, significantly above the neutral midpoint of 4 (one-sample Wilcoxon signed-rank test, $W=2415$, $p<.001$).}{ ($SD = 0.73$, 95\% CI $[5.35, 5.70]$).} Error bars represent 95\% confidence intervals. Full statistical details are provided in Appendix~\ref{sec:appendix_descriptive_statistics}.}
  \label{fig:questionnaire_agency-barplot}
\end{figure}

Figure~\ref{fig:questionnaire_agency-barplot} shows participants' learner agency ratings after interacting with the effectiveness-aware Crossley argument diagram. Ratings were high overall ($M = 5.52$, $SD = 0.73$, $95\%~CI = [5.35, 5.70]$), indicating that participants generally perceived a high degree of control over their revision decisions. Construct definitions and scoring are described in Appendix~\ref{sec:appendix_questionnaire_design}, and the full item wording is reported in Appendix~\ref{sec:appendix_full_questionnaire}.

\subsubsection{Interaction Log Findings}

Interaction logs showed that writers selectively navigated the argument diagram rather than following its top-to-bottom order. Among essays in which writers interacted with at least two distinct argument elements, 83.9\% showed some deviation from the displayed order, indicating that writers moved between argument elements freely  rather than progressing sequentially. Writers also returned to previously inspected elements rather than clicking through the diagram once and moving on: 63.7\% of engaged essays contained at least one revisit, where the return followed a pause or an intervening edit rather than an immediate repeated click. Moreover, interaction with the diagram did not uniformly lead to a corresponding revision: 9.5\% of revealed suggestions were ignored or left unchanged. Together, these patterns suggest that writers chose where to focus their revision and whether to make changes based on their own judgment.

\subsubsection{Qualitative Findings}

Across participants, the effectiveness-aware Crossley diagram functioned as a visual map for diagnosing and prioritizing argumentative problems. Its structural representation made argumentative components visible in relation to one another, while color-coded effectiveness cues helped distinguish stronger and weaker elements. Participants described using these cues to decide which parts of their arguments required attention. P4, P6, and P8 described missing components becoming immediately apparent, prompting them to add examples or reasons to support their claims. P12, for instance, added both a counterargument and a rebuttal after seeing these elements flagged as absent. The diagram supported agency by helping writers identify problems without prescribing how to fix them. P3 explained that ``the tree diagram made the essay’s structure much clearer''.


These accounts help explain the non-linear navigation observed in the interaction logs. Rather than inspecting elements in a fixed top-to-bottom sequence, participants described moving between parts of the diagram according to what they considered most relevant to their current revision needs. For example, P10 revisited a weak rebuttal and replaced ``minor inconvenience,'' which trivialized the opposing view, with the more measured ``slight challenge.'' Similarly, participants described returning to previously inspected elements after making changes elsewhere. P12, for example, returned to a highlighted element after recognizing that a paragraph lacked supporting evidence and used the diagram to reassess the revision.


\rebdel{Together, the stimulated-recall accounts suggest that the non-linear navigation and substantive revisits observed in the logs reflected writers' ongoing decisions about where to direct their revision attention, rather than a fixed interaction sequence. The logs therefore provide behavioral evidence consistent with self-directed interaction, while the interviews provide insight into the reasoning behind those behaviors.}



\section{Study 2: Evaluating Staged Feedback}\label{sec:study2}

\subsection{Participants}

Study 2 presents a condition-level analysis of the same 80-participant quantitative cohort introduced in Study 1; it does not involve a separately recruited sample. At the outset of the evaluation, participants were randomly assigned in equal numbers to the Immediate Feedback condition (n = 40) or the Staged Feedback condition (n = 40). \rebdel{Study 1 pooled the included participants across conditions because both interfaces used the same effectiveness-aware Crossley argument diagram, whereas Study 2 compares outcomes according to the assigned feedback condition.} Of the 80 participants, 71 completed the post-session questionnaire and were included in the questionnaire analyses reported below (Immediate Feedback: n = 35; Staged Feedback: n = 36). 

In Section~\ref{sec:expert_linguistic_results}, we refer to essays from the expert-review subset (Appendix~\ref{sec:appendix_analytic_procedure}) by case ID. \textbf{C} denotes a case from the Immediate Feedback condition (e.g., C11), and \textbf{T} denotes a case from the Staged Feedback condition (e.g., T06, T10, T14). These case IDs are distinct from the P1--P12 identifiers used for the Study 1 stimulated-recall sample (Section~\ref{sec:study1_participants}) and refer to a different set of participants.

\subsection{Experiment \& Methodology}
\begin{figure*}[t]
  \centering
  \includegraphics[width=\textwidth]{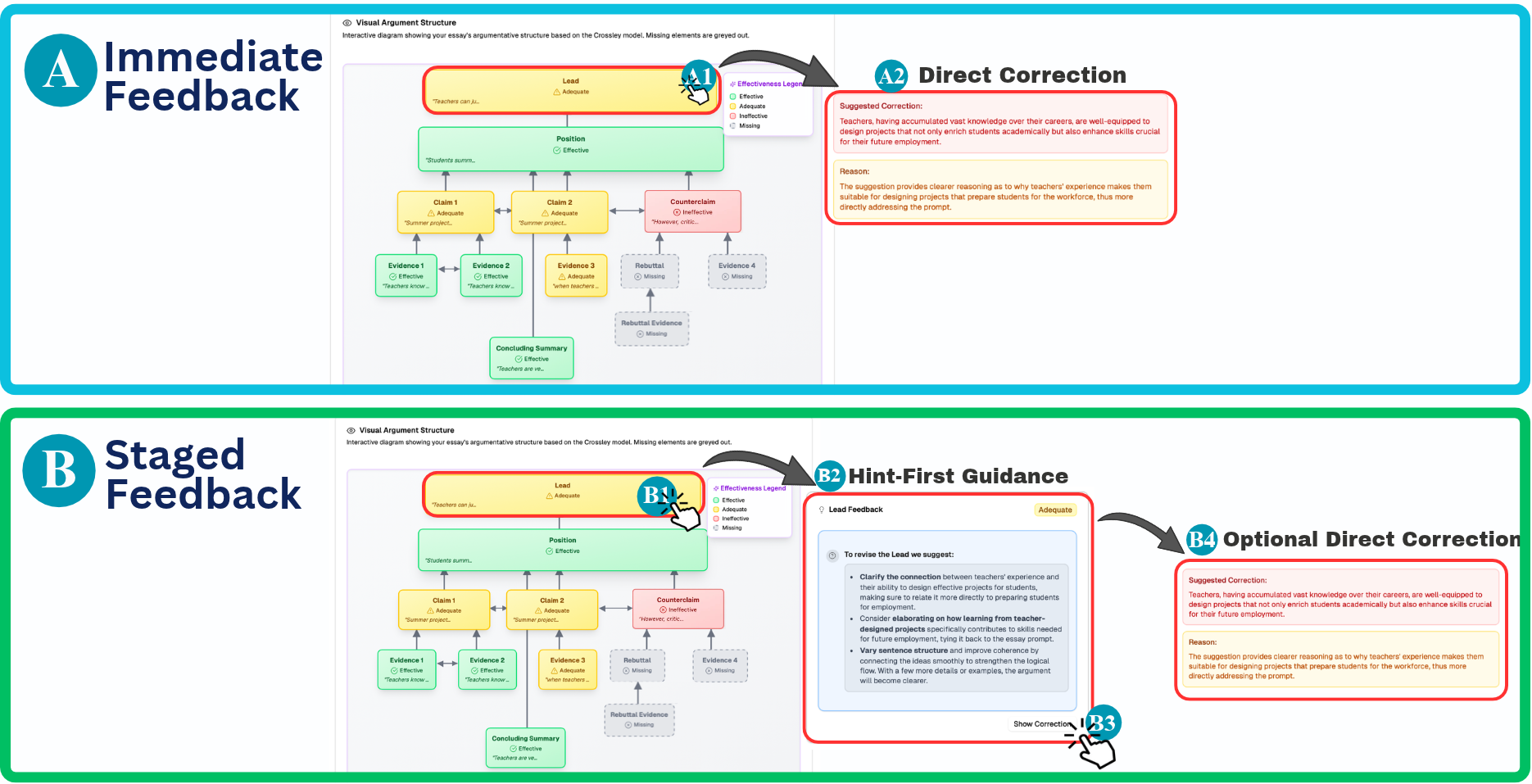}
  \Description{Two interface screenshots comparing Immediate Feedback (top, panel A) and Staged Feedback (bottom, panel B). In panel A, clicking a diagram element (A1) immediately opens a panel showing the AI-generated correction and its reasoning (A2). In panel B, clicking a diagram element (B1) opens a hint-first guidance panel with reflective suggestions but no correction (B2); the writer must click "Show Correction" (B3) to reveal the same direct correction shown in panel A (B4).}
  \caption{\textbf{Immediate Feedback and Staged Feedback interfaces.} Both conditions used the same effectiveness-aware Crossley diagram to identify argument elements needing revision. In Immediate Feedback\cnum{A}, selecting an element \cnum{A1} immediately revealed the suggested correction and its explanation\cnum{A2}. In Staged Feedback\cnum{B}, selecting an element\cnum{B1} first revealed an indirect hint with reflective, non-corrective suggestions \cnum{B2}; writers could then optionally reveal the same direct correction \cnum{B4} by clicking ``Show Correction'' \cnum{B3}.}
  \label{fig:interface_comparison}
\end{figure*}

To answer RQ2, we compared the two conditions, which used the same argument analysis \rebdel{and feedback content} but differed in how corrections were disclosed. Both conditions used the same effectiveness-aware Crossley diagram, element detection, effectiveness labels, and AI-generated corrections. They differed \rebdel{only} in how the corrections were presented (Figure~\ref{fig:interface_comparison}). In Immediate Feedback, selecting an element\cnum{A1} immediately revealed the correction and its explanation\cnum{A2}. In Staged Feedback, selecting an element\cnum{B1} first showed a \rebdel{location cue and} reflective hint\cnum{B2}; writers could then choose to reveal the correction by selecting ``Show Correction'' \cnum{B3}\cnum{B4}.

\subsubsection{Quantitative Setup}

Participants were randomly assigned to either Immediate Feedback or Staged Feedback, with each participant completing two writing-and-revision sessions using the assigned interface. \rebadd{In each session, participants wrote and revised an argumentative essay of 200–300 words; the questionnaire was completed once, after the final session, and took about 15 minutes.} We examined whether staged disclosure affected calibrated reliance, ownership/authorship, and voice preservation. Calibrated reliance was assessed through both self-reported measures and behavioral indicators of AI feedback use, including which nodes writers inspected, whether they revealed deeper feedback, and whether they adopted, modified, or rejected suggestions \cite{Griffiths2023AgenticWrittenFeedback, Bandura2001AgenticPerspective, Brod2023AgencyEdTech}. \rebadd{Because only three reliance items were worded identically across conditions (six items in Immediate Feedback, eight scored items in Staged Feedback), we also compared these three items individually. We report unadjusted $p$-values and checked them against a Holm--Bonferroni correction across calibrated reliance, ownership/authorship, and voice preservation, and across the three shared items \cite{Holm1979}. No item responses were missing among the 71 questionnaire completers.}



\paragraph{Feedback-depth indicators} We also tracked how far participants progressed through the staged levels before completing revision. $R_{\text{no-L3}}$ is the percentage of eligible sessions in which the student completed revision without ever revealing Level~3 (a direct correction). For the Staged Feedback condition, we additionally recorded $R_{\text{no-L2}}$, the percentage of sessions completed without reaching Level~2, as an indicator of how often the Level~1 location cue alone was sufficient for the writer to complete revision.

\paragraph{Calibrated reliance indicators}
Behavioral reliance was examined by comparing the similarity between AI-generated suggestions and students' subsequent revisions. For essays in which Level~3 feedback was accessed, we calculated the similarity between each AI suggestion and the corresponding revised text using Python's \texttt{SequenceMatcher}. Rather than imposing categorical similarity thresholds, similarity was retained as a continuous measure. \rebrep{We compared the distributions of suggestion--revision similarity between the Immediate and Staged Feedback conditions, alongside}{\texttt{Sequence\allowbreak Matcher} gives one similarity score for each suggestion--revision pair, and we read these scores alongside} qualitative coding of whether participants adopted, modified, or rejected suggestions.


We define the calibrated reliance rate $R_{\text{CR}}$ as:
\[
R_{\text{CR}} = \frac{\#(\text{Level~3 essays with }\ge 1\text{ adapted suggestion})}{\#(\text{essays where Level~3 feedback was accessed})} \times 100
\]

\subsubsection{Expert Linguistic Analysis}\label{sec:expert_linguistic_method}

We also conducted an expert linguistic analysis of a subset of essays with complete interaction logs. Using comparative discourse analysis across initial drafts, intermediate revisions, final drafts, and the system feedback shown at each step, two linguistics experts compared Immediate Feedback and Staged Feedback cases to examine how ownership/authorship and argumentative voice were preserved or displaced during revision. We treated this analysis as convergent evidence for psychological ownership, understood as a sense that the text is ``mine,'' made visible in writers' control over revisions, self-investment in reworking suggestions, and transformation of AI-proposed language into self-authored phrasing \cite{Pierce2001PsychologicalOwnershipTheory, Pierce2003StateOfPsychologicalOwnership}.

To assess voice, the experts drew on stance-and-engagement analysis in L2 argumentative writing, attending to self-mention, hedges, boosters, attitude markers, and evaluative positioning to determine whether revisions preserved the writer's rhetorical presence rather than replacing it with generic AI wording \cite{Hyland2005StanceEngagement, Zhao2013AuthorialVoice, Yoon2017Voice}. Case-selection rationale and analytic procedure are reported in Appendix~\ref{sec:appendix_analytic_procedure}, with additional expert-comparison examples in Appendices~\ref{sec:appendix_baseline_examples} and~\ref{sec:appendix_multilevel_examples}.

\subsection{Results}

\begin{figure*}[t]
  \centering
  \includegraphics[width=\textwidth]{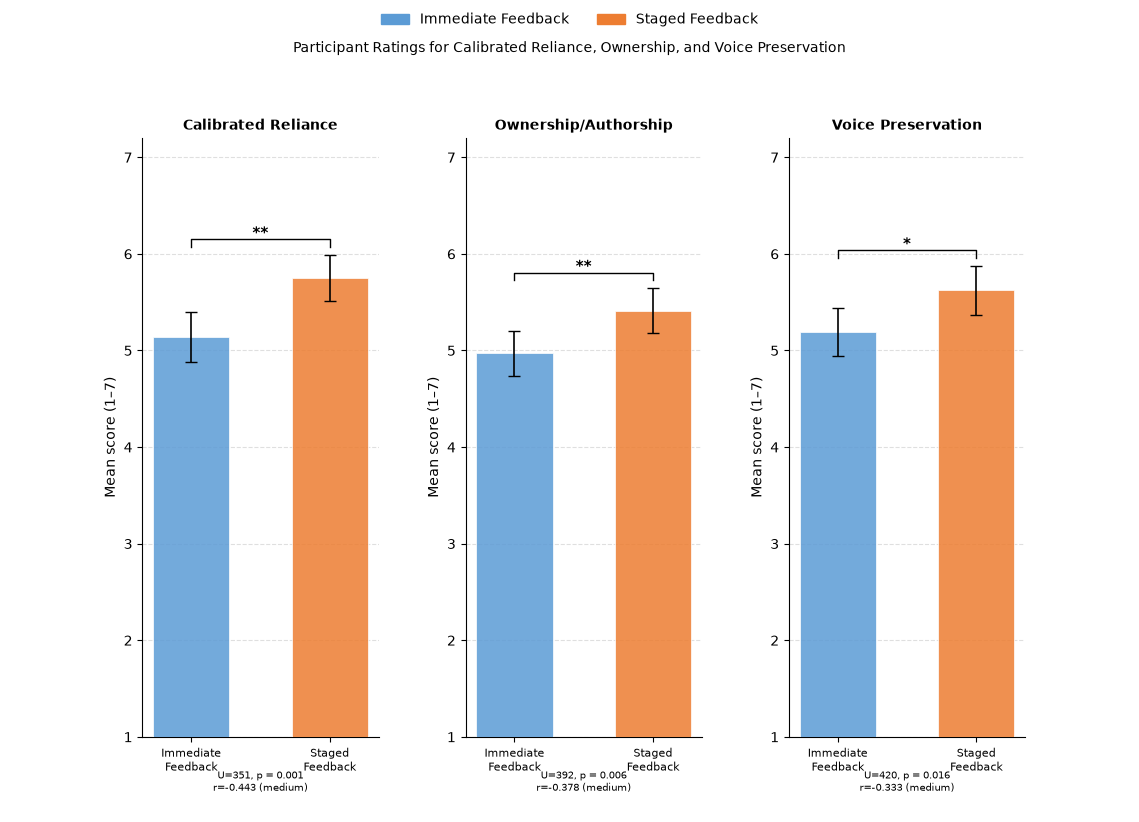}
  \Description{Three bar charts comparing Immediate Feedback (blue, n = 35) and Staged Feedback (orange, n = 36) on 1 to 7 scales with 95 percent confidence intervals. Calibrated Reliance: 5.14 vs. 5.75, U = 351, p = .001. Ownership/Authorship: 4.97 vs. 5.41, U = 392, p = .006. Voice Preservation: 5.20 vs. 5.63, U = 420.5, p = .016.}
  \caption{\textbf{Effects of staged feedback on calibrated reliance, ownership/authorship, and voice preservation.} Ratings are compared between the Immediate Feedback and Staged Feedback interfaces, which shared the same Crossley argument diagram but differed in feedback disclosure strategy. Mann–Whitney U statistics, p-values, and rank-biserial correlations ($r$) are reported. Error bars represent 95\% confidence intervals. Full statistical details are provided in the Appendix.}
  \label{fig:questionnaire-distributions}
\end{figure*}

\subsubsection{Questionnaire Results}

Among questionnaire completers (immediate feedback: $n = 35$; staged feedback: $n = 36$), Figure~\ref{fig:questionnaire-distributions} summarizes self-reported outcomes across the three target dimensions. Participants in the Staged Feedback condition reported higher calibrated reliance ($M = 5.75$) than those in the Immediate Feedback condition ($M = 5.14$), $U=351.0$, $p=.001$, $r=-.443$. They also reported greater ownership/authorship in the Staged Feedback condition ($M=5.41$) than in the Immediate Feedback condition \rebrep{($M=4.80$)}{($M=4.97$)}, \rebrep{$U=322.0$}{$U=392.0$}, \rebrep{$p<.001$}{$p=.006$}, \rebrep{$r=-.489$}{$r=-.378$}. Voice preservation was likewise higher in the Staged Feedback condition ($M=5.63$) than in the Immediate Feedback condition ($M=5.20$), $U=420.5$, $p=.016$, $r=-.333$. \rebadd{On the three identically worded reliance items, only one differed: Staged Feedback participants more strongly agreed that they used the system as guidance rather than as the final authority (Table~\ref{tab:reliance-common-items}).}

\subsubsection{Interaction Log Findings}

Interaction logs further showed that participants in both conditions began revising before accessing direct corrective feedback. This pattern is consistent with the effectiveness-aware Crossley diagram providing a shared basis for identifying and acting on revision targets before direct textual assistance was revealed. However, Staged Feedback participants were much more likely to complete revision without revealing Level~3 feedback ($R_{\text{no-L3}} = 63.16\%$ vs. $10.00\%$ in Immediate Feedback), and a smaller subset completed revision without reaching Level~2 ($R_{\text{no-L2}} = 10.53\%$). Among those that reached Level~3, the calibrated reliance rate was $R_{\text{CR}} = 71.43\%$, indicating that most students adapted rather than copied AI suggestions directly.


\subsubsection{Expert Linguistic Analysis}\label{sec:expert_linguistic_results}

Expert review showed the clearest between-condition difference in preservation of ownership over the revised text. In Immediate Feedback cases, students often moved close to the AI's sentence structure and argumentative packaging, suggesting weaker textual ownership. For instance, C11 revised \textit{``real names can reduce online crime''} to \textit{``real-name policies help reduce online crime because users are accountable for their actions,''} largely mirroring the system's framing. In contrast, Staged Feedback participants more often re-authored feedback into their own formulations. T06 expanded \textit{``using real names online may cause problems''} into a more specific claim about exposure of personal information and identity theft. T10 and T14 likewise transformed simple claims into more balanced, self-developed arguments. Overall, these cases suggest that Staged Feedback better supported self-authored reformulation rather than near-verbatim uptake of AI wording.

Expert review also suggested better preservation of argumentative voice in the Staged Feedback condition. Immediate feedback revisions often shifted toward neutral, generic phrasing with fewer explicit stance cues. By contrast, Staged Feedback writers more often retained or strengthened evaluative language and individualized rhetorical framing. T08 used a clear personal stance: \textit{``I believe that requiring real names online may increase trust between users, but it also creates unnecessary privacy risks.''} T03 used concessive framing to balance benefits and harms, and T11 inserted explicit personal evaluation with \textit{``in my opinion''}. These revisions did more than improve clarity; they preserved the writer's position, tone, and rhetorical style while strengthening the argument. Taken together, the examples suggest that Staged Feedback helped students elaborate claims without flattening them into generic AI-like prose, consistent with the higher Voice Preservation ratings.

\subsubsection{Stimulated Recall Findings}

Participants' use of Revisage showed calibrated reliance rather than simple acceptance or rejection. Some participants treated highlighted cues as implicit instructions for change: P9 and P11 said they \textit{``assumed any hint implied a required change,''} which suggests that flagged nodes could feel too authoritative. Most participants, however, verified suggestions before acting on them. P1 reported first reading the rationale, then checking whether the revision fit the surrounding text and ``read naturally'' in the essay. P10 similarly said they \textit{``used the diagram as a guide,''} but compared it against the original sentence and kept their own wording ``if it was already better.'' P12 echoed this stance, explaining they had \textit{``more confidence in [their] own writing''} because the diagram emphasized structure and might not always match their goals. Some participants also engaged in exploratory revision loops rather than linear uptake. P4 repeatedly added, undid, and rewrote transitions, using the feedback to generate ideas. Others directly rejected feedback they thought was wrong, such as when P6 noted the system did not recognize a concession as a rebuttal.

\section{Discussion}

\subsection{The Crossley Diagram Supported Self-Directed Revision}
The findings suggest that the effectiveness-aware Crossley diagram supported opportunities for self-directed revision by making argumentative problems visible while leaving writers to determine where and how to revise. Participants reported a high level of perceived control over their revision decisions ($M = 5.52$ on a 7-point scale), indicating a generally strong sense of learner agency after interacting with the system.

The interaction logs provide complementary behavioral evidence of this revision process. Writers did not simply follow the diagram's fixed top-to-bottom order: among essays with at least two engaged elements, 83.9\% showed some deviation from the displayed order. Writers also returned to previously inspected elements, with 63.7\% of engaged essays showing a substantive revisit\rebdel{, defined as a return after a gap of at least 60 seconds or after an intervening edit}. These patterns indicate that writers did not uniformly follow a single prescribed interaction path.

The stimulated-recall interviews help explain these interaction patterns. Writers described selecting elements according to their own judgments about what needed attention, sometimes revising directly from the diagram and sometimes seeking additional textual feedback when the visual information was insufficient. For example, participants returned to particular claims, evidence, or rebuttals when they identified them as requiring further development. Thus, the logs show what writers did, while the interviews provide evidence about why they made those choices.

Together, these findings suggest that the Crossley diagram supported a self-directed revision process in which writers could identify, prioritize, and revisit argumentative elements according to their own revision needs\rebdel{: the logs show how writers navigated and revisited the diagram, while the interviews explain why they made those choices}.

The findings above concern the effectiveness-aware Crossley diagram, which was shared across both interface conditions. We therefore examined writers' interactions with the diagram across the pooled sample rather than treating feedback condition as the primary comparison. The following sections instead examine how the delivery of textual feedback differed between the Immediate and Staged Feedback conditions, while the underlying diagram and diagnostic information remained constant.


\subsection{Staged Feedback Supported Calibrated Reliance on AI}

Rather than increasing trust in AI feedback, Revisage supported writers in evaluating when and how much to rely on it. Its layered feedback structure gave writers the option to stop after receiving less explicit guidance or to request more assistance. This was reflected in the interaction logs: a substantial share of Staged Feedback sessions were completed without ever revealing Level 3 ($R_{\text{no-L3}} = 63.16\%$, reported in the Interaction Log Findings above), suggesting that many writers completed their revision without requesting the direct correction. When writers did progress to Level 3, interview accounts showed that some evaluated the additional information against their intended meaning and the surrounding context before adopting it. P1, for example, explained that they \textit{``first looked at the revision reason provided by the tool, then checked whether it fit the original text''}.


However, the findings reveal a design tension: cues intended to support reflection could also be read as signals that revision was required. Some participants, including P9 and P11, treated every visual hint as requiring revision, revealing moments of over-acceptance and showing how visual salience can unintentionally signal authority. This suggests a key design challenge: emphasis must communicate optionality rather than obligation, potentially through confidence indicators or uncertainty cues. Other participants demonstrated stronger calibration through exploratory ``add--undo--revise'' cycles. P4, for example, treated feedback as a set of hypotheses to test, evaluating and discarding suggestions before settling on a final phrasing. Together, these behaviors show how staged feedback can support a more evaluative relationship with AI suggestions, in which writers question, verify, and selectively integrate system feedback rather than treating it as an instruction to follow.

\subsection{Staged Feedback Helped Writers Transform Rather Than Transfer AI Suggestions}

The Staged Feedback design helped writers use AI assistance while keeping the final text recognizably their own. This matters because authorship here was not only a matter of who produced the final words, but also whether students still felt that the essay was genuinely theirs. Psychological ownership refers to the sense that a target is ``mine,'' and prior work argues that it grows through control, intimate knowledge, and self-investment \cite{Pierce2001PsychologicalOwnershipTheory, Pierce2003StateOfPsychologicalOwnership}. Staged feedback gave writers control over when to reveal help, whether to use it, and how to incorporate it into their revisions. Rather than importing AI text directly, participants in the Staged Feedback group transformed suggestions into self-authored language, suggesting that progressive disclosure may help preserve authorship while still providing substantive writing assistance. \rebadd{One explanation consistent with these results is priming: a correction seen before writers have formed their own view can anchor wording and framing \cite{Bhat2023NextPhrase, JakeschEtAl2023OpinionatedLMs}, and hint-first disclosure postpones that anchor until after the writer has attempted a revision.}

The quantitative findings support this interpretation: participants in the Staged Feedback condition reported greater ownership/authorship than those in the Immediate Feedback condition ($M = 5.41$ vs. \rebrep{\mbox{$M = 4.80$}, \mbox{$U = 322.0$}, \mbox{$p < .001$}, \mbox{$r = -.489$}}{$M = 4.97$, $U = 392.0$, $p = .006$, $r = -.378$}). Expert linguistic analysis results provided convergent support, showing that Immediate Feedback participants more often closely adopted the AI's sentence structures and argumentative style, whereas Staged Feedback participants more often integrated suggestions into their own words.

This difference suggests that Staged Feedback may preserve authorship not simply by reducing AI use, but by changing how AI suggestions are incorporated into the writing process. When assistance was progressively disclosed, writers had opportunities to consider the problem, decide whether further assistance was necessary, and transform the suggestion rather than simply transfer it into the essay. The design therefore supported transformation rather than direct transfer of AI-generated language.

\subsection{Staged Feedback Strengthened Arguments Without Flattening Authorial Voice}

Revisage also helped preserve argumentative voice, which in student writing depends not only on correctness but on stance, evaluation, and rhetorical framing. Prior L2 writing research links authorial voice to discourse features such as self-mentions, attitude markers, hedges, boosters, and concessive structures \cite{Zhao2013AuthorialVoice, Yoon2017Voice}. The voice-preservation ratings and discourse-feature comparison reported in Section~\ref{sec:expert_linguistic_results} are consistent with this pattern: Staged Feedback writers more often retained markers of stance and evaluation, while Immediate Feedback revisions more often shifted toward a neutral, generic register with fewer explicit stance cues.

This finding is distinct from the authorship result above: it is not only that Staged Feedback writers kept control of their wording, but that the wording they kept retained their stance and evaluative positioning rather than converging on a flattened register. That the two measures moved together in this study is consistent with staged feedback supporting both, but they remain conceptually and methodologically separable, and we would not expect them to always co-occur -- an interface could plausibly support self-authored wording that still adopts a neutral tone, or vice versa. This pattern also aligns with HCI work showing that writers care less about a strict human--AI boundary than about whether the final text still sounds authentic and personally endorsable \cite{HwangEtAl2025Authenticity}.




\subsection{Design Implications}

The findings suggest that learner agency in AI-supported writing can be supported through two separable mechanisms. First, an interpretable representation of the argument can allow writers to determine where revision is needed. Second, controllable feedback disclosure can give writers control over when and how much additional assistance to obtain. \rebdel{Revisage combines these mechanisms by using the Crossley diagram to show writers where problems occur in their arguments and progressive disclosure to let them decide when to seek more explicit feedback.}

The diagram gave writers control over \textit{where} to focus, while progressive disclosure gave them control over \textit{how much assistance} to obtain after identifying a problem. In the Immediate Feedback condition, writers could move directly from an identified problem to a corrective suggestion. In the Staged Feedback condition, writers could additionally determine whether to reveal progressively more detailed assistance. Thus, progressive disclosure did not establish the initial source of learner control; instead, it extended that control into the writer's interaction with AI assistance \cite{Bandura2001AgenticPerspective, Brod2023AgencyEdTech, Griffiths2023AgenticWrittenFeedback}.

The findings also reveal an important design tension. Feedback cues intended to support reflection can be interpreted as signals that revision is required. The fact that some participants treated highlighted hints as mandatory changes suggests that systems should make the optionality of AI feedback explicit. Rather than presenting visual emphasis as an implicit command to revise, future systems could communicate uncertainty or confidence and frame suggestions as possibilities for consideration.

Finally, the findings suggest that AI writing support should prioritize transformation rather than transfer. Progressive disclosure can create space for writers to consider problems, decide whether additional assistance is needed, and reformulate suggestions in their own language. This may allow AI systems to provide substantive writing support while reducing the tendency toward homogeneous or generic AI-generated prose. Revisage illustrates how the design of both \textit{what writers see} and \textit{when they see it} can shape how they engage with AI assistance. More broadly, revision-by-escalation offers a design pattern for intelligent writing interfaces that pair inspectable diagnostics with user-controlled generative intervention, making both what writers revise and how much AI help they receive negotiable.

\section{Limitations \& Future Work}

This work has several limitations that open directions for future research. First, the evaluation focused on first-year ESL undergraduates writing short argumentative essays, so the findings may not generalize to other populations, proficiency levels, genres, or higher-stakes writing contexts. Future studies should test Revisage with multilingual writers, disciplinary writing, and authentic classroom assignments. Second, the study captured short-term revision outcomes and perceptions rather than durable learning gains. As recent HCI work on reflective revision has noted, longitudinal deployments are needed to understand whether interface scaffolds change writing practice over time \cite{ZhangEtAl2025Friction}. Third, our system depends on LLM-based argument parsing and feedback generation. Misclassification of argumentative elements~\cite{xia2026annotate} or overly fluent suggestions may still steer writers toward inappropriate revisions, even when progressive disclosure slows acceptance. Future work should incorporate uncertainty cues, teacher review, and stronger provenance for how feedback was produced. Fourth, ownership and voice were measured through self-report, behavioral proxies, and expert review of a purposive subset, which provides triangulation but not a complete account of authenticity. \rebadd{Similarly, our reliance measures describe how writers used suggestions rather than whether that use was appropriate, because suggestion quality was not rated and the reliance items differed between interfaces \cite{Schemmer2023AppropriateReliance}.} Follow-up work could add reader judgments and finer-grained linguistic analyses. \rebrep{Finally}{Fifth}, we compared Revisage only against a diagram-matched direct-feedback \rebrep{baseline}{condition}; broader comparisons with chat-based, personalized, and teacher-mediated workflows would clarify which interface mechanisms drive reflection, agency, and authorship. \rebadd{Finally, Revisage commits to one argument framework. Writers who are unfamiliar with its categories, find them restrictive, or prefer to plan with less structure may treat the diagram as a template to fill in rather than a tool for thinking, and its effectiveness labels, which encode a rubric rather than a particular audience, should remain advisory. Future versions could let writers hide the diagram and work from hints alone, or adapt the labels to better reflect their own planning approach.}

\section{Conclusion}

Revisage Analytics investigates two decisions that one-shot AI writing interfaces often collapse: what should be revised and how much help the system should provide. Across a randomized diagram-matched comparison, interaction-log analysis, stimulated-recall interviews, and expert linguistic review, writers used the effectiveness-aware Crossley diagram to diagnose argumentative problems, navigate among revision targets nonlinearly, revisit earlier decisions, and revise before seeking direct corrections. With the visualization, diagnostic information, and underlying corrections held constant, Staged Feedback produced significantly higher self-reported calibrated reliance, authorship, and voice preservation than Immediate Feedback; many writers completed revisions without direct corrections, while those who requested them often transformed suggestions into self-authored language. These findings motivate revision-by-escalation, a mixed-initiative paradigm that makes revision targets inspectable and the intensity of AI assistance writer-controlled. By turning direct correction from a default output into an optional resource, this approach offers a reusable design pattern for moving AI writing support from answer delivery toward reflective revision while preserving writer agency, authorship, and voice.

\begin{acks}
\rebadd{This work was supported by research funds XJTLU RDF-23-02-073 and TDFEASE-R1-2526-80, and Research Centre for AI and Education IEI202504.}
\end{acks}

\section*{GenAI Usage Disclosure}

The Revisage system incorporated generative AI models as part of the experimental interface: GPT-4.1-2025-04-14 was used for argument-structure detection, GPT-4o was used to generate Level 2 reflective feedback, and GPT-4o-mini was used to generate Level 3 revision suggestions and rationales. GPT-5 was used to edit author-written manuscript text for grammatical corrections and copyediting. All study design decisions, data collection, analyses, interpretations, and final manuscript content were determined, reviewed, and verified by the human authors, who take full responsibility for the paper. All AI-generated outputs were reviewed, tested, and edited by the authors to ensure factual accuracy and reproducibility, in accordance with ACM’s policy on the use of generative AI.

\bibliographystyle{ACM-Reference-Format}
\bibliography{references}

@String{Computing = "Computing" }

@String{Computer = "{IEEE} Computer" }

@String{Academic = "Academic Press" }

@String{Springer = "Springer-Verlag" }

@inproceedings{Gero2023SocialDynamics,
  author    = {Katy Ilonka Gero and Tao Long and Lydia B. Chilton},
  title     = {Social Dynamics of AI Support in Creative Writing},
  booktitle = {Proceedings of the CHI Conference on Human Factors in Computing Systems},
  articleno = {245},
  numpages  = {15},
  year      = {2023},
  publisher = {Association for Computing Machinery},
  address   = {New York, NY, USA},
  doi       = {10.1145/3544548.3580782}
}

@article{Chuang2022ArgumentStructure,
  author  = {Ping-Lin Chuang and Xun Yan},
  title   = {An Investigation of the Relationship between Argument Structure and Essay Quality in Assessed Writing},
  journal = {Journal of Second Language Writing},
  volume  = {56},
  pages   = {100892},
  year    = {2022},
  doi     = {10.1016/j.jslw.2022.100892}
}

@article{Yasuda2023ConstructArgument,
  author  = {Sachiko Yasuda},
  title   = {What Does It Mean to Construct an Argument in Academic Writing? A Synthesis of English for General Academic Purposes and English for Specific Academic Purposes Perspectives},
  journal = {Journal of English for Academic Purposes},
  volume  = {66},
  pages   = {101307},
  year    = {2023},
  doi     = {10.1016/j.jeap.2023.101307}
}

@article{Yoon2017Voice,
  author  = {Hyung-Jo Yoon},
  title   = {Textual Voice Elements and Voice Strength in {EFL} Argumentative Writing},
  journal = {Assessing Writing},
  volume  = {32},
  pages   = {72--84},
  year    = {2017},
  doi     = {10.1016/j.asw.2017.02.002}
}

@inproceedings{Purwanto2025VisualFeedback,
  author    = {Purwanto, Erick and Xiao, Xinyi and Liao, Junhong and Niu, Tianchen and Liu, Ediyanto},
  title     = {{AI-Generated Visual Feedback as a Writing Aid: Improving Visual Data Description Skills in EFL Learners}},
  booktitle = {Advancing CALL: New Research Agendas -- {EUROCALL} 2025 Short Papers},
  editor    = {Choubsaz, Yazdan and Díez-Arcón, Paz and Gimeno-Sanz, Ana and Morgana, Valentina and Murphy, Amanda C. and Seracini, Francesca Luisa},
  publisher = {Editorial Universitat Politècnica de València},
  address   = {Valencia, Spain},
  year      = {2025},
  pages     = {282--292},
  doi       = {10.4995/EuroCALL2025.2025.21168},
  isbn      = {978-84-1396-326-6}
}

@article{Zou2025VisualisedGenAI,
  author  = {Bin Zou and Chenghao Wang and Huimin He and Congxin Li and Erick Purwanto and Ping Wang},
  title   = {Enhancing EFL Writing with Visualised GenAI Feedback: A Cognitive Affective Theory of Learning Perspective on Revision Quality, Emotional Response, and Human-Computer Interaction},
  journal = {Learning and Motivation},
  volume  = {91},
  pages   = {102158},
  year    = {2025},
  doi     = {10.1016/j.lmot.2025.102158},
  url     = {https://doi.org/10.1016/j.lmot.2025.102158}
}

@article{ReedWaltonMacagno2007ArgumentDiagramming,
  author       = {Reed, Chris and Walton, Douglas and Macagno, Fabrizio},
  title        = {Argument Diagramming in Logic, Law and Artificial Intelligence},
  journal      = {Knowledge Engineering Review},
  year         = {2007},
  volume       = {22},
  number       = {1},
  pages        = {87--109},
  doi          = {10.1017/S0269888907001051},
}

@incollection{ferris2006does,
  author    = {Ferris, Dana},
  title     = {Does Error Feedback Help Student Writers? New Evidence on the Short- and Long-Term Effects of Written Error Correction},
  booktitle = {Feedback in Second Language Writing: Contexts and Issues},
  editor    = {Hyland, Ken and Hyland, Fiona},
  publisher = {Cambridge University Press},
  address   = {Cambridge},
  year      = {2006},
  pages     = {81--104},
  doi       = {10.1017/CBO9781139524742.007},
  url       = {https://doi.org/10.1017/CBO9781139524742.007}
}

@article{bitchener2008value,
  author    = {Bitchener, John and Knoch, Ute},
  title     = {The Value of Written Corrective Feedback for Migrant and International Students},
  journal   = {Language Teaching Research},
  volume    = {12},
  number    = {3},
  pages     = {409--431},
  year      = {2008},
  issn      = {1362-1688},
  publisher = {SAGE Publications},
  doi       = {10.1177/1362168808089924},
  url       = {https://doi.org/10.1177/1362168808089924}
}

@article{Banaruee01012018,
author = {Banaruee, Hassan and Khatin-Zadeh, Omid and Ruegg, Rachael},
editor = {Barton, Georgina},
title = {Recasts vs. direct corrective feedback on writing performance of high school EFL learners},
journal = {Cogent Education},
volume = {5},
number = {1},
pages = {1455333},
year = {2018},
publisher = {Cogent OA},
doi = {10.1080/2331186X.2018.1455333},
}

@book{hitchcock2006arguing,
  title     = {Arguing on the Toulmin Model: New Essays in Argument Analysis and Evaluation},
  author    = {Hitchcock, David and Verheij, Bart},
  volume    = {10},
  year      = {2006},
  publisher = {Springer},
  address   = {Dordrecht, Netherlands},
  isbn      = {978-1-4020-4937-8},
  doi       = {10.1007/978-1-4020-4938-5},
}

@article{crossley2016development,
  author    = {Crossley, Scott A. and Kyle, Kristopher and McNamara, Danielle S.},
  title     = {The development and use of cohesive devices in {L2} writing and their relations to judgments of essay quality},
  journal   = {Journal of Second Language Writing},
  volume    = {32},
  pages     = {1--16},
  year      = {2016},
  issn      = {1060-3743},
  publisher = {Elsevier},
  doi       = {10.1016/j.jslw.2016.01.003},
  url       = {https://doi.org/10.1016/j.jslw.2016.01.003}
}

@article{Stevenson2016CriticalInterpretativeSynthesis,
  author    = {Marie Stevenson},
  title     = {A Critical Interpretative Synthesis: The Integration of Automated Writing Evaluation into Classroom Writing Instruction},
  year      = {2016},
  journal   = {Computers and Composition},
  volume    = {42},
  pages     = {1--16},
  doi       = {10.1016/j.compcom.2016.05.001},
  url       = {https://doi.org/10.1016/j.compcom.2016.05.001}
}

@article{ZhangHyland2025DigitalLiteracyAWE,
  author    = {Zhe Victor Zhang and Ken Hyland},
  title     = {The Role of Digital Literacy in Student Engagement with Automated Writing Evaluation ({AWE}) Feedback on Second Language Writing},
  year      = {2025},
  journal   = {Computer Assisted Language Learning},
  volume    = {38},
  number    = {5--6},
  pages     = {1060--1085},
  doi       = {10.1080/09588221.2023.2256815},
  url       = {https://doi.org/10.1080/09588221.2023.2256815}
}

@article{CrossleyTianWan2022ArgumentationFeatures,
  author    = {Scott A. Crossley and Yu Tian and Qian Wan},
  title     = {Argumentation Features and Essay Quality: Exploring Relationships and Incidence Counts},
  year      = {2022},
  journal   = {Journal of Writing Research},
  volume    = {14},
  number    = {1},
  pages     = {1--34},
  doi       = {10.17239/jowr-2022.14.01.01},
  url       = {https://doi.org/10.17239/jowr-2022.14.01.01}
}

@inproceedings{LeeLiangYang2022CoAuthor,
  author    = {Mina Lee and Percy Liang and Qian Yang},
  title     = {{CoAuthor}: Designing a Human-{AI} Collaborative Writing Dataset for Exploring Language Model Capabilities},
  year      = {2022},
  isbn      = {9781450391573},
  publisher = {Association for Computing Machinery},
  address   = {New York, NY, USA},
  url       = {https://doi.org/10.1145/3491102.3502030},
  doi       = {10.1145/3491102.3502030},
  booktitle = {Proceedings of the 2022 CHI Conference on Human Factors in Computing Systems},
  articleno = {388},
  numpages  = {19},
  location  = {New Orleans, LA, USA},
  series    = {CHI '22}
}

@inproceedings{ZhangGaoDhaliwalLi2023VISAR,
  author    = {Zheng Zhang and Jie Gao and Ranjodh Singh Dhaliwal and Toby Jia-Jun Li},
  title     = {{VISAR}: A Human-{AI} Argumentative Writing Assistant with Visual Programming and Rapid Draft Prototyping},
  year      = {2023},
  isbn      = {9781450399982},
  publisher = {Association for Computing Machinery},
  address   = {New York, NY, USA},
  url       = {https://doi.org/10.1145/3586183.3606800},
  doi       = {10.1145/3586183.3606800},
  booktitle = {Proceedings of the 36th Annual ACM Symposium on User Interface Software and Technology},
  articleno = {5},
  numpages  = {30},
  location  = {San Francisco, CA, USA},
  series    = {UIST '23}
}

@inproceedings{RezaEtAl2024ABScribe,
  author    = {Mohi Reza and Nathan M. Laundry and Ilya Musabirov and Peter Dushniku and Zhi Yuan Michael Yu and Kashish Mittal and Tovi Grossman and Michael Liut and Anastasia Kuzminykh and Joseph Jay Williams},
  title     = {{ABScribe}: Rapid Exploration \& Organization of Multiple Writing Variations in Human-{AI} Co-Writing Tasks using Large Language Models},
  year      = {2024},
  isbn      = {9798400703300},
  publisher = {Association for Computing Machinery},
  address   = {New York, NY, USA},
  url       = {https://doi.org/10.1145/3613904.3641899},
  doi       = {10.1145/3613904.3641899},
  booktitle = {Proceedings of the 2024 CHI Conference on Human Factors in Computing Systems},
  articleno = {1042},
  numpages  = {18},
  location  = {Honolulu, HI, USA},
  series    = {CHI '24}
}

@inproceedings{SiddiquiPeaSubramonyam2025ScriptShift,
  author    = {Momin N. Siddiqui and Roy D. Pea and Hari Subramonyam},
  title     = {{Script\&Shift}: A Layered Interface Paradigm for Integrating Content Development and Rhetorical Strategy with {LLM} Writing Assistants},
  year      = {2025},
  isbn      = {9798400713941},
  publisher = {Association for Computing Machinery},
  address   = {New York, NY, USA},
  url       = {https://doi.org/10.1145/3706598.3714119},
  doi       = {10.1145/3706598.3714119},
  booktitle = {Proceedings of the 2025 CHI Conference on Human Factors in Computing Systems},
  articleno = {532},
  numpages  = {19},
  location  = {Yokohama, Japan},
  series    = {CHI '25}
}

@inproceedings{ZhangEtAl2025Friction,
  author    = {Chao Zhang and Kexin Ju and Peter Bidoshi and Yu-Chun Grace Yen and Jeffrey M. Rzeszotarski},
  title     = {{Friction}: Deciphering Writing Feedback into Writing Revisions through {LLM}-Assisted Reflection},
  year      = {2025},
  isbn      = {9798400713941},
  publisher = {Association for Computing Machinery},
  address   = {New York, NY, USA},
  url       = {https://doi.org/10.1145/3706598.3714316},
  doi       = {10.1145/3706598.3714316},
  booktitle = {Proceedings of the 2025 CHI Conference on Human Factors in Computing Systems},
  articleno = {935},
  numpages  = {27},
  location  = {Yokohama, Japan},
  series    = {CHI '25}
}

@inproceedings{ZhangEtAl2025Synthia,
  author    = {Chao Zhang and Kexin Ju and Zhuolun Han and Yu-Chun Grace Yen and Jeffrey M. Rzeszotarski},
  title     = {{Synthia}: Visually Interpreting and Synthesizing Feedback for Writing Revision},
  year      = {2025},
  isbn      = {9798400718397},
  publisher = {Association for Computing Machinery},
  address   = {New York, NY, USA},
  url       = {https://doi.org/10.1145/3746059.3747703},
  doi       = {10.1145/3746059.3747703},
  booktitle = {Proceedings of the 38th Annual ACM Symposium on User Interface Software and Technology},
  articleno = {88},
  numpages  = {16},
  location  = {Busan, Republic of Korea},
  series    = {UIST '25}
}

@inproceedings{JakeschEtAl2023OpinionatedLMs,
  author    = {Maurice Jakesch and Advait Bhat and Daniel Buschek and Lior Zalmanson and Mor Naaman},
  title     = {Co-Writing with Opinionated Language Models Affects Users' Views},
  year      = {2023},
  isbn      = {9781450394215},
  publisher = {Association for Computing Machinery},
  address   = {New York, NY, USA},
  url       = {https://doi.org/10.1145/3544548.3581196},
  doi       = {10.1145/3544548.3581196},
  booktitle = {Proceedings of the 2023 CHI Conference on Human Factors in Computing Systems},
  articleno = {111},
  numpages  = {15},
  location  = {Hamburg, Germany},
  series    = {CHI '23}
}

@inproceedings{LiLiangPengYin2024ValueBenefitsConcerns,
  author    = {Zhuoyan Li and Chen Liang and Jing Peng and Ming Yin},
  title     = {The Value, Benefits, and Concerns of Generative {AI}-Powered Assistance in Writing},
  year      = {2024},
  isbn      = {9798400703300},
  publisher = {Association for Computing Machinery},
  address   = {New York, NY, USA},
  url       = {https://doi.org/10.1145/3613904.3642625},
  doi       = {10.1145/3613904.3642625},
  booktitle = {Proceedings of the 2024 CHI Conference on Human Factors in Computing Systems},
  articleno = {1048},
  numpages  = {25},
  location  = {Honolulu, HI, USA},
  series    = {CHI '24}
}

@inproceedings{DhillonEtAl2024ScaffoldingCoWriting,
  author    = {Paramveer S. Dhillon and Somayeh Molaei and Jiaqi Li and Maximilian Golub and Shaochun Zheng and Lionel P. Robert},
  title     = {Shaping Human-{AI} Collaboration: Varied Scaffolding Levels in Co-Writing with Language Models},
  year      = {2024},
  isbn      = {9798400703300},
  publisher = {Association for Computing Machinery},
  address   = {New York, NY, USA},
  url       = {https://doi.org/10.1145/3613904.3642134},
  doi       = {10.1145/3613904.3642134},
  booktitle = {Proceedings of the 2024 CHI Conference on Human Factors in Computing Systems},
  articleno = {1044},
  numpages  = {18},
  location  = {Honolulu, HI, USA},
  series    = {CHI '24}
}

@inproceedings{KadomaEtAl2024InclusionControlOwnership,
  author    = {Kowe Kadoma and Marianne Aubin Le Quere and Xiyu Jenny Fu and Christin Munsch and Danae Metaxa and Mor Naaman},
  title     = {The Role of Inclusion, Control, and Ownership in Workplace {AI}-Mediated Communication},
  year      = {2024},
  isbn      = {9798400703300},
  publisher = {Association for Computing Machinery},
  address   = {New York, NY, USA},
  url       = {https://doi.org/10.1145/3613904.3642650},
  doi       = {10.1145/3613904.3642650},
  booktitle = {Proceedings of the 2024 CHI Conference on Human Factors in Computing Systems},
  articleno = {1016},
  numpages  = {10},
  location  = {Honolulu, HI, USA},
  series    = {CHI '24}
}

@inproceedings{HeHoudeWeisz2025Attribution,
  author    = {Jessica He and Stephanie Houde and Justin D. Weisz},
  title     = {Which Contributions Deserve Credit? Perceptions of Attribution in Human-{AI} Co-Creation},
  year      = {2025},
  isbn      = {9798400713941},
  publisher = {Association for Computing Machinery},
  address   = {New York, NY, USA},
  url       = {https://doi.org/10.1145/3706598.3713522},
  doi       = {10.1145/3706598.3713522},
  booktitle = {Proceedings of the 2025 CHI Conference on Human Factors in Computing Systems},
  articleno = {540},
  numpages  = {18},
  location  = {Yokohama, Japan},
  series    = {CHI '25}
}

@inproceedings{AgarwalNaamanVashistha2025HomogenizeWriting,
  author    = {Dhruv Agarwal and Mor Naaman and Aditya Vashistha},
  title     = {{AI} Suggestions Homogenize Writing Toward Western Styles and Diminish Cultural Nuances},
  year      = {2025},
  isbn      = {9798400713941},
  publisher = {Association for Computing Machinery},
  address   = {New York, NY, USA},
  url       = {https://doi.org/10.1145/3706598.3713564},
  doi       = {10.1145/3706598.3713564},
  booktitle = {Proceedings of the 2025 CHI Conference on Human Factors in Computing Systems},
  articleno = {1117},
  numpages  = {21},
  location  = {Yokohama, Japan},
  series    = {CHI '25}
}

@article{HwangEtAl2025Authenticity,
  author    = {Angel Hsing-Chi Hwang and Q. Vera Liao and Su Lin Blodgett and Alexandra Olteanu and Adam Trischler},
  title     = {'It was 80\% me, 20\% {AI}': Seeking Authenticity in Co-Writing with Large Language Models},
  year      = {2025},
  journal   = {Proceedings of the ACM on Human-Computer Interaction},
  volume    = {9},
  number    = {2},
  articleno = {CSCW122},
  numpages  = {41},
  doi       = {10.1145/3711020},
  url       = {https://doi.org/10.1145/3711020}
}

@inproceedings{QinEtAl2026AIPersonalizationParadox,
  author    = {Qin, Peinuan and Yang, Chi-Lan and
               Boonprakong, Nattapat and Chen, Jingzhu and
               Tan, Yugin and Lee, Yi-Chieh},
  title     = {{AI} Personalization Paradox: Reading Highlights
               for Personalized {AI}-Assisted Writing Increases
               Engagement but Undermines Autonomy and Ownership},
  booktitle = {Proceedings of the 2026 CHI Conference on
               Human Factors in Computing Systems},
  year      = {2026},
  isbn      = {9798400722783},
  publisher = {Association for Computing Machinery},
  address   = {New York, NY, USA},
  doi       = {10.1145/3772318.3791502},
  url       = {https://doi.org/10.1145/3772318.3791502},
  articleno = {1374},
  pages     = {1--17},
  numpages  = {17},
  location  = {Barcelona, Spain},
  series    = {CHI '26}
}

@article{winstone2017useful,
  author    = {Winstone, Naomi E. and Nash, Robert A. and Rowntree, James and Parker, Michael},
  title     = {‘It’d Be Useful, but I Wouldn’t Use It’: Barriers to University Students’ Feedback Seeking and Recipience},
  journal   = {Studies in Higher Education},
  volume    = {42},
  number    = {11},
  pages     = {2026--2041},
  year      = {2017},
  month     = nov,
  publisher = {Taylor \& Francis},
  doi       = {10.1080/03075079.2015.1130032},
  url       = {https://doi.org/10.1080/03075079.2015.1130032}
}

@article{Pierce2001PsychologicalOwnershipTheory,
  author  = {Jon L. Pierce and Tatiana Kostova and Kurt T. Dirks},
  title   = {Toward a Theory of Psychological Ownership in Organizations},
  journal = {Academy of Management Review},
  volume  = {26},
  number  = {2},
  pages   = {298--310},
  year    = {2001},
  doi     = {10.5465/AMR.2001.4378028}
}

@article{Pierce2003StateOfPsychologicalOwnership,
  author  = {Jon L. Pierce and Tatiana Kostova and Kurt T. Dirks},
  title   = {The State of Psychological Ownership: Integrating and Extending a Century of Research},
  journal = {Review of General Psychology},
  volume  = {7},
  number  = {1},
  pages   = {84--107},
  year    = {2003},
  doi     = {10.1037/1089-2680.7.1.84}
}

@article{Zhao2013AuthorialVoice,
  author  = {Cecilia Guanfang Zhao},
  title   = {Measuring Authorial Voice Strength in {L2} Argumentative Writing: The Development and Validation of an Analytic Rubric},
  journal = {Language Testing},
  volume  = {30},
  number  = {2},
  pages   = {201--230},
  year    = {2013},
  doi     = {10.1177/0265532212456965}
}

@article{dempsey2010stimulated,
  author    = {Dempsey, Nicholas P.},
  title     = {Stimulated Recall Interviews in Ethnography},
  journal   = {Qualitative Sociology},
  volume    = {33},
  number    = {3},
  pages     = {349--367},
  year      = {2010},
  month     = {September},
  publisher = {Springer},
  doi       = {10.1007/s11133-010-9157-x},
  url       = {https://doi.org/10.1007/s11133-010-9157-x}
}

@article{Cohen1960Kappa,
  author  = {Jacob Cohen},
  title   = {A Coefficient of Agreement for Nominal Scales},
  journal = {Educational and Psychological Measurement},
  year    = {1960},
  volume  = {20},
  number  = {1},
  pages   = {37--46},
  doi     = {10.1177/001316446002000104}
}

@article{Griffiths2023AgenticWrittenFeedback,
  author  = {Camilla Mutoni Griffiths and Lisel Murdock-Perriera and Jennifer L. Eberhardt},
  title   = {{``Can You Tell Me More About This?''}: Agentic Written Feedback, Teacher Expectations, and Student Learning},
  journal = {Contemporary Educational Psychology},
  year    = {2023},
  volume  = {73},
  pages   = {102145},
  doi     = {10.1016/j.cedpsych.2022.102145}
}

@article{Fetters2022JointDisplays,
  author  = {Michael D. Fetters and Chihiro Tajima},
  title   = {Joint Displays of Integrated Data Collection in Mixed Methods Research},
  journal = {International Journal of Qualitative Methods},
  year    = {2022},
  volume  = {21},
  pages   = {16094069221104564},
  doi     = {10.1177/16094069221104564}
}

@article{Fetters2013AchievingIntegration,
  author  = {Michael D. Fetters and Leslie A. Curry and John W. Creswell},
  title   = {Achieving Integration in Mixed Methods Designs---Principles and Practices},
  journal = {Health Services Research},
  year    = {2013},
  volume  = {48},
  number  = {6 Pt 2},
  pages   = {2134--2156},
  doi     = {10.1111/1475-6773.12117}
}

@article{Brod2023AgencyEdTech,
  author    = {Brod, Garvin and Kucirkova, Natalia and Shepherd, Joshua and Jolles, Dietsje and Molenaar, Inge},
  title     = {Agency in Educational Technology: Interdisciplinary Perspectives and Implications for Learning Design},
  journal   = {Educational Psychology Review},
  volume    = {35},
  number    = {1},
  pages     = {25},
  year      = {2023},
  month     = feb,
  doi       = {10.1007/s10648-023-09749-x},
  url       = {https://doi.org/10.1007/s10648-023-09749-x},
  issn      = {1573-336X},
  publisher = {Springer}
}

@article{Bandura2001AgenticPerspective,
  author  = {Albert Bandura},
  title   = {Social Cognitive Theory: An Agentic Perspective},
  journal = {Annual Review of Psychology},
  year    = {2001},
  volume  = {52},
  number  = {1},
  pages   = {1--26},
  doi     = {10.1146/annurev.psych.52.1.1}
}

@article{Hyland2005StanceEngagement,
  author    = {Hyland, Ken},
  title     = {Stance and Engagement: A Model of Interaction in Academic Discourse},
  journal   = {Discourse Studies},
  volume    = {7},
  number    = {2},
  pages     = {173--192},
  year      = {2005},
  doi       = {10.1177/1461445605050365},
  url       = {https://doi.org/10.1177/1461445605050365},
  publisher = {SAGE Publications}
}

@inproceedings{WuEtAl2022AIChains, 
author = {Wu, Tongshuang and Terry, Michael and Cai, Carrie Jun}, title = {AI Chains: Transparent and Controllable Human-AI Interaction by Chaining Large Language Model Prompts}, year = {2022}, isbn = {9781450391573}, publisher = {Association for Computing Machinery}, address = {New York, NY, USA}, url = {https://doi.org/10.1145/3491102.3517582}, doi = {10.1145/3491102.3517582}, booktitle = {Proceedings of the 2022 CHI Conference on Human Factors in Computing Systems}, articleno = {385}, numpages = {22}, location = {New Orleans, LA, USA}, series = {CHI '22} }

@inproceedings{Schemmer2023AppropriateReliance,
author = {Schemmer, Max and Kuehl, Niklas and Benz, Carina and Bartos, Andrea and Satzger, Gerhard},
title = {Appropriate Reliance on AI Advice: Conceptualization and the Effect of Explanations},
year = {2023},
isbn = {9798400701061},
publisher = {Association for Computing Machinery},
address = {New York, NY, USA},
url = {https://doi.org/10.1145/3581641.3584066},
doi = {10.1145/3581641.3584066},
booktitle = {Proceedings of the 28th International Conference on Intelligent User Interfaces},
pages = {410–422},
numpages = {13},
location = {Sydney, NSW, Australia},
series = {IUI '23}
}

@inproceedings{Prante2002IdeaFinding,
  author    = {Thorsten Prante and Carsten Magerkurth and Norbert A. Streitz},
  title     = {Developing {CSCW} Tools for Idea Finding: Empirical Results and Implications for Design},
  booktitle = {Proceedings of the 2002 ACM Conference on Computer Supported Cooperative Work},
  series    = {CSCW '02},
  pages     = {106--115},
  year      = {2002},
  publisher = {Association for Computing Machinery},
  address   = {New York, NY, USA},
  doi       = {10.1145/587078.587094}
}

@inproceedings{Bhat2023NextPhrase,
  author    = {Advait Bhat and Saaket Agashe and Parth Oberoi and Niharika Mohile and Ravi Jangir and Anirudha Joshi},
  title     = {Interacting with Next-Phrase Suggestions: How Suggestion Systems Aid and Influence the Cognitive Processes of Writing},
  booktitle = {Proceedings of the 28th International Conference on Intelligent User Interfaces},
  series    = {IUI '23},
  pages     = {436--452},
  year      = {2023},
  publisher = {Association for Computing Machinery},
  address   = {New York, NY, USA},
  doi       = {10.1145/3581641.3584060}
}

@article{Crossley2024PERSUADE2,
  author    = {Crossley, Scott A. and Tian, Yu and
               Baffour, Perpetual and Franklin, Alex and
               Benner, Meg and Boser, Ulrich},
  title     = {A large-scale corpus for assessing written
               argumentation: {PERSUADE} 2.0},
  journal   = {Assessing Writing},
  volume    = {61},
  articleno = {100865},
  numpages = {5},
  year      = {2024},
  month     = jul,
  publisher = {Elsevier},
  issn      = {1075-2935},
  doi       = {10.1016/j.asw.2024.100865},
  url       = {https://doi.org/10.1016/j.asw.2024.100865}
}

@article{Holm1979,
  author  = {Sture Holm},
  title   = {A Simple Sequentially Rejective Multiple Test Procedure},
  journal = {Scandinavian Journal of Statistics},
  volume  = {6},
  number  = {2},
  pages   = {65--70},
  year    = {1979}
}

@inproceedings{liu2026crafting,
  author    = {Liu, Yijun and Gallagher, John R. and
               Sterman, Sarah and August, Tal},
  title     = {From Crafting Text to Crafting Thought:
               Grounding {AI} Writing Support to Writing Center Pedagogy},
  booktitle = {Proceedings of the 2026 CHI Conference on
               Human Factors in Computing Systems},
  series    = {CHI '26},
  year      = {2026},
  month     = apr,
  articleno = {81},
  numpages  = {36},
  publisher = {Association for Computing Machinery},
  address   = {New York, NY, USA},
  location  = {Barcelona, Spain},
  isbn      = {979-8-4007-2278-3},
  doi       = {10.1145/3772318.3790292},
  url       = {https://doi.org/10.1145/3772318.3790292}
}

@inproceedings{park2026authorship,
  author    = {Park, Yeon Su and Arvi, Nadia Azzahra Putri and
               Kim, Seoyoung and Kim, Juho},
  title     = {Authorship Drift: How Self-Efficacy and Trust
               Evolve During {LLM}-Assisted Writing},
  booktitle = {Proceedings of the 2026 CHI Conference on
               Human Factors in Computing Systems},
  series    = {CHI '26},
  year      = {2026},
  month     = apr,
  articleno = {1549},
  numpages  = {18},
  publisher = {Association for Computing Machinery},
  address   = {New York, NY, USA},
  location  = {Barcelona, Spain},
  isbn      = {979-8-4007-2278-3},
  doi       = {10.1145/3772318.3790276},
  url       = {https://doi.org/10.1145/3772318.3790276}
}

@article{li2025visualcodemooc,
  author  = {Mingyuan Li and
             Duan Wang and
             Erick Purwanto and
             Thomas Selig and
             Qing Zhang and
             Hai-Ning Liang},
  title   = {{VisualCodeMOOC}: A course platform for
             algorithms and data structures integrating
             a conversational agent for enhanced learning
             through dynamic visualizations},
  journal = {SoftwareX},
  year    = {2025},
  volume  = {30},
  pages   = {102072},
  doi     = {10.1016/j.softx.2025.102072}
}

@article{xia2026annotate,
  author  = {Detong Xia and
             J. Elliott Casal and
             Erick Purwanto and
             Natasha Atmadja},
  title   = {Can {LLMs} effectively annotate learner
             writing? {Prompting} strategies and
             proficiency effects in annotating {L2}
             learner argumentative essays},
  journal = {System},
  year    = {2026},
  volume  = {143},
  pages   = {104169},
  doi     = {10.1016/j.system.2026.104169}
}
 
\appendix
 
\renewcommand{\thetable}{A\arabic{table}}
\renewcommand{\thefigure}{A\arabic{figure}}
\setcounter{table}{0}
\setcounter{figure}{0}
 
\section{Fine-Tuning Dataset and System Reproducibility}
\label{sec:appendix_dataset_details}
 
\subsection{Fine-Tuning Dataset \& Training Setup}
\label{sec:appendix_finetuning_dataset}
 
\paragraph{Dataset.}
The argument-analysis model was fine-tuned on 780 student essays covering six writing prompts and CEFR proficiency levels A2--B2~\cite{xia2026annotate}. The essays were annotated by two English-language educators. This annotation task was distinct from the qualitative revision-behavior coding reported in Appendix~\ref{sec:appendix_qualitative_coding}.
Each essay was annotated for its argumentative structure using nine element types: \textit{Lead, Position, Claim, Evidence, Counterclaim, Counterargument\_Evidence, Rebuttal, Rebuttal\_Evidence,} and \textit{Concluding Statement}. Each identified argumentative element was additionally assigned one of three effectiveness labels: \textit{Effective, Adequate,} or \textit{Ineffective}.
 
\paragraph{Annotation procedure and agreement.}
Annotation proceeded in two phases. In a pilot phase, the two educators independently annotated a shared set of material, identifying argumentative spans, assigning each span one of the nine structural roles listed above, and assigning an effectiveness label according to shared annotation guidelines. Overall inter-rater agreement on the pilot annotations was high (Cohen's $\kappa = .83$), with comparable agreement across proficiency levels (A2: $\kappa = .86$; B2: $\kappa = .81$). The two annotators then compared their annotations in detail and discussed instances of disagreement.

Full-scale annotation of all 780 essays was subsequently conducted by one annotator on a topic-by-topic basis. After completing the annotation for each topic, the second annotator reviewed a randomly selected 10\% sample of essays from that topic for quality control. This iterative checking process was used to monitor annotation consistency across topics. When potential issues were identified, the two annotators discussed and resolved the discrepancies before proceeding to the next topic.

 
\paragraph{Model validation.}
We validated the resulting analysis pipeline using the 780 annotated essays and held-out test sets. The fine-tuned GPT-4.1 model achieved an F1-score of 0.84 for argumentative-element detection and 0.81 for effectiveness classification. We additionally conducted robustness checks across prompt types and CEFR proficiency levels (A2--B2). Performance remained stable across the evaluated structural categories and proficiency levels.

\paragraph{Representative annotation example.}

Table~\ref{tab:finetuning_example} provides a representative excerpt from the fine-tuning dataset (Essay 32, prompt topic: mandatory military service, CEFR level B2), showing five annotated segments alongside both human annotators' labels and the corresponding LLM output. The first two rows also serve as a concrete example of model error: both annotators labeled these spans \textit{Lead}, while the model labeled them \textit{Counterclaim}\rebrep{ (see the \emph{Error analysis} paragraph below)}{; this Lead/Counterclaim confusion arises when an essay opens by stating the opposing view.}
 
\begin{table*}[htbp]
\centering
\caption{Representative example of the human annotation used for fine-tuning, compared against LLM output (Essay 32, ``military\_B2'').}
\scriptsize
\begin{tabular}{p{6.0cm}p{1.6cm}p{1.6cm}p{1.6cm}p{1.8cm}}
\toprule
\textbf{Segment} & \textbf{Annotator 1} & \textbf{Annotator 2} & \textbf{LLM label} \\
\midrule
Some people may argue that having all Korean men to complete military service is too harsh
&
Lead
&
Lead
&
Counterclaim
\\
They insist that spending almost two years in army is waste of time
&
Lead
&
Lead
&
Counterclaim
\\
However, in my opinion, all Korean men should be forced to complete military service for following reasons
&
Position
&
Position
&
Position
 
\\
First of all, the main assertion of people who speak of completing military service as a waste of time cannot be agreed
&
Claim
&
Claim
&
Claim
 
\\
Spending two years is not a waste of time, but a meaningful experience that cannot be earned in any other society
&
Evidence
&
Evidence
&
Evidence
 
\\
\bottomrule
\end{tabular}
\label{tab:finetuning_example}
\Description{Table of five essay segments from Essay 32 with each annotator's label and the LLM label; the first two segments are labeled Lead by both annotators but Counterclaim by the model.}
\end{table*}
 
\subsection{Inference and Feedback-Generation Pipeline}
\label{sec:appendix_inference_pipeline}
 
\paragraph{Model and inference.}
The argument-structure model is a fine-tuned checkpoint of \texttt{gpt-4.1-2025-04-14}, fine-tuned on the 780 human-annotated essays described above. When a user selects \textit{Analyze Essay}, the client issues a single HTTP request to the backend analysis endpoint; the essay is first sent to this fine-tuned model, which identifies argumentative elements and assigns an effectiveness label to each. \rebdel{The complete production inference prompt is provided below.}
 
\paragraph{Output normalization.}
The fine-tuned model's output is processed by a deterministic backend normalization pipeline. First, the XML-tagged output is extracted using regular-expression-based parsing. Element-specific identifiers are then mapped to the canonical argumentative roles used by the visualization. The resulting structure is normalized into the fixed Crossley argument-diagram schema.
 
The normalization step also resolves references between related elements, such as evidence and the claim that it supports. Missing argumentative elements are represented explicitly as ``Missing'' nodes rather than being silently removed from the diagram.
The text spans returned by the model are aligned to the original essay using normalized substring matching. This alignment allows each diagram element to be linked to its corresponding text in the writing interface.
 
\paragraph{Feedback generation.}
Although the client issues only one HTTP request per \textit{Analyze Essay} click, the backend does not generate all three feedback levels from a single model call. Once the fine-tuned model's output has been parsed and normalized, the endpoint runs two further, sequential model calls before responding:

\begin{itemize}
\item A first call generates indirect, reflective feedback for every identified element in a single batched request; this content constitutes the Level~2 hints.
\item A second call generates a direct revision suggestion together with a short pedagogical rationale for every element that was not rated \textit{Effective}; this content constitutes the Level~3 guidance. Elements already rated \textit{Effective} do not receive Level~3 content.
\end{itemize}
 
Level~1 (the structural overview and effectiveness-coded diagram) is therefore populated directly from the fine-tuned model's output, while Levels~2 and 3 are each populated from their own dedicated model call. All calls complete before the backend responds, so from the client's perspective the full analysis is still delivered in one request-response cycle, and the staged presentation in the interface does not require additional client-server round trips when the learner moves between feedback levels. The response-time estimate reported in Appendix~\ref{sec:appendix_system_latency} therefore reflects the latency of this full chained sequence, not a single inference pass.
 
This decomposition follows established practice in LLM/prompt chaining, in which a complex generation task is broken into a sequence of smaller, focused model calls rather than issued as a single monolithic request~\cite{WuEtAl2022AIChains}: Step~1 keeps every element's reflective feedback in one focused, retriable call, and Step~2 isolates the more constrained suggestion/rationale generation for only the elements that need it. The two steps also use different model tiers: Step~1 uses \texttt{gpt-4o}, whose greater capacity better supports the nuanced, pedagogically-calibrated indirect language required across all elements at once, while Step~2 uses the smaller \texttt{gpt-4o-mini}, which is sufficient for the more constrained, templated suggestion-and-rationale generation applied only to non-Effective elements — matching model capacity to task complexity rather than using one model throughout.

\paragraph{Deterministic post-processing.}
After model inference, the backend performs parsing, schema normalization, missing-element insertion, and text-span alignment. These operations do not require additional model inference. The resulting normalized representation is passed to the Crossley argument diagram and feedback interface.
 
\subsection{System Response Time \& Performance Latency}
\label{sec:appendix_system_latency}
 
Because production logs did not record a model-completion timestamp, end-to-end response time was estimated as the interval between each \textit{analyze\_clicked} event and the first subsequent \textit{analysis\_highlight} rendering event in the same session:
 
\[
T_{\mathrm{response}}
=
T_{\mathrm{first\;analysis\_highlight}}
-
T_{\mathrm{analyze\_clicked}}.
\]
 
This captures the combined time for model inference, network communication, and client-side rendering rather than isolated model inference time. The \rebrep{mean}{median} estimated response time was approximately 32.6 seconds.
 
Because \textit{analysis\_highlight} is recorded when the analyzed elements are persisted and rendered by the client, this measure approximates the point at which the analysis becomes visible to the writer. We report it as an estimate of user-perceived waiting time rather than as a direct measure of backend inference latency.
 
\section{Participant Demographics and Background}
\label{sec:appendix_demographics}
 
\subsection{Quantitative Study Participants}
\label{sec:appendix_demographics_quant}
 
Demographic and background information was collected through a pre-study questionnaire for participants included in the analysis ($n = 71$). Participants were first-year undergraduate students aged 18--20 years ($M = 18.41$, $SD = 0.55$). The sample included 38 female participants, 20 male participants, and 12 who preferred not to disclose their gender; one response was missing.
 
All participants were non-native English speakers. All participants reported prior experience with CET-4 or CET-6, while none reported having taken IELTS or TOEFL.
 
\subsection{Qualitative Study Participants}
\label{sec:appendix_demographics_qual}
 
The qualitative study involved 12 undergraduate students ($n = 12$) aged 18--20. All participants self-identified as non-native English speakers and ESL writers. Participants were selected to represent novice ESL writers, consistent with the requirements of the argumentative writing task.
 
No additional demographic breakdown was collected for the qualitative sample, as the study focused on participants' revision behaviors and interactions with the system.
 
\subsection{Recruitment}
\label{sec:appendix_recruitment}
Participants for both the quantitative and qualitative studies were recruited from a first-year undergraduate cohort through course announcements and word of mouth. The study was conducted as part of a course activity.
 
\subsection{Compensation}
\label{sec:appendix_compensation}
Participants did not receive monetary compensation. Participation was voluntary.
 
\subsection{Exclusion Criteria}
\label{sec:appendix_exclusion_criteria}
 
Participants were required to have sufficient English proficiency to complete the argumentative writing task. Participants who did not complete the post-session questionnaire or whose interaction logs were incomplete were excluded from analysis, resulting in a final sample of $n = 71$ participants.
 
\subsection{Language Background}
\label{sec:appendix_language_background}
 
Participants' self-reported English writing confidence was generally low. Only 5 out of 71 participants (7.0\%) agreed or strongly agreed that they were confident in their English writing ability.
 
\subsection{Writing Experience}
\label{sec:appendix_writing_experience}
 
Twenty-two participants (31.0\%) reported having received argumentative writing training prior to university.
 
Twenty-nine participants (40.8\%) reported that they typically plan the structure of their essays in advance.
 
\subsection{AI Tool Experience}
\label{sec:appendix_ai_tool_experience}
 
Fifty-five participants (77.5\%) reported prior experience using AI-supported writing tools.
 
Common uses of AI tools included:
\begin{itemize}
    \item brainstorming or generating ideas (39/71, 54.9\%)
    \item grammar correction (30/71, 42.3\%)
    \item paraphrasing or sentence rewriting (30/71, 42.3\%)
\end{itemize}
 
\section{Self-Report Measures}
\label{sec:appendix_self_report}
 
\subsection{Questionnaire Design}
\label{sec:appendix_questionnaire_design}
 
Participants completed a post-session questionnaire using 7-point Likert-scale items (1 = strongly disagree, 7 = strongly agree). The questionnaire assessed four constructs: \textit{Agency}, \textit{Calibrated Reliance}, \textit{Ownership/Authorship}, and \textit{Voice Preservation}. Items were adapted across conditions to reflect differences in interaction design while maintaining alignment at the construct level.
 
\subsection{Scoring Procedure}
\label{sec:appendix_scoring_procedure}
 
For each participant, scores for each construct were computed as the mean of the corresponding items. Negatively worded items (e.g., ``The AI overshadowed my contribution'') were reverse-coded prior to aggregation. Higher scores indicate stronger agreement with the construct.
 
\subsection{Reliability Note}
\label{sec:appendix_reliability_note}
 
Reliability estimates for qualitative coding (Cohen's $\kappa$) are reported in Appendix~\ref{sec:appendix_irr}.
 
\subsection{Descriptive Statistics}
\label{sec:appendix_descriptive_statistics}

\paragraph{Study 1}
Because Study 1 examined the effectiveness-aware Crossley diagram, which was identical across interface conditions, Agency was analyzed across the full pooled Study 1 sample ($N = 71$) rather than by condition. The pooled mean agency rating was $M = 5.52$, $SD = 0.73$, significantly above the neutral midpoint of the 7-point scale (one-sample Wilcoxon signed-rank test, $W = 2415$, $p < .001$; Figure~\ref{fig:questionnaire_agency-barplot}). A secondary, exploratory comparison between the two feedback-delivery conditions found no statistically significant difference (Immediate Feedback: $M = 5.48$, $SD = 0.80$; Staged Feedback: $M = 5.57$, $SD = 0.67$; $U = 579.5$, $p = .563$, $r = -.080$). This pattern is consistent with the shared diagram being associated with similar levels of perceived Agency across conditions.

\paragraph{Study 2}
The Immediate Feedback/Staged Feedback grouping is introduced in Study 2. Table~\ref{tab:likert-results} summarizes the mean scores, standard deviations, and statistical comparisons between conditions for the three constructs introduced in Study 2. Statistical comparisons are based on Mann–Whitney U tests, with rank-biserial correlation ($r$) reported as the effect size.
 
\begin{table*}[ht]
\centering
\caption{Self-report outcomes by condition for the Study 2 constructs (means, standard deviations, and Mann–Whitney U test results with rank-biserial effect sizes). IF = Immediate Feedback; SF = Staged Feedback.}
\Description{Table of mean, standard deviation, Mann-Whitney U, p, and rank-biserial r for Calibrated Reliance, Ownership/Authorship, and Voice Preservation, comparing Immediate and Staged Feedback.}
\begin{tabular}{lccccccc}
\toprule
\textbf{Dimension} & \textbf{IF M} & \textbf{IF SD} & \textbf{SF M} & \textbf{SF SD} & \textbf{$U$} & \textbf{$p$} & \textbf{$r$} \\
\midrule
Calibrated Reliance & 5.14 & 0.75 & 5.75 & 0.71 & 351.0 & .001 & -.443 \\
Ownership/Authorship & 4.97 & 0.67 & 5.41 & 0.69 & 392.0 & .006 & -.378 \\
Voice Preservation & 5.20 & 0.73 & 5.63 & 0.75 & 420.5 & .016 & -.333 \\
\bottomrule
\end{tabular}
\label{tab:likert-results}
\end{table*}
 
\paragraph{Interpretation of Results.} 
For \textit{Calibrated Reliance}, the Staged Feedback condition showed higher scores (Immediate Feedback: $M = 5.14$, Staged Feedback: $M = 5.75$), with a statistically significant difference ($p = .001$, $r = -0.443$). This indicates a moderate effect, suggesting that Staged Feedback supported more reflective and selective use of AI suggestions.

For \itshape Ownership/Authorship\upshape , participants in the Staged Feedback condition again reported higher scores (Immediate Feedback: \rebrep{\mbox{$M = 4.80$}}{$M = 4.97$}, Staged Feedback: \mbox{$M = 5.41$}), with a statistically significant difference (\rebrep{\mbox{$p < .001$}, \mbox{$r = -0.489$}}{$p = .006$, $r = -0.378$}). This moderate effect suggests that students experienced a stronger sense of authorship over their writing when using Staged Feedback.

For \itshape Voice Preservation\upshape , the Staged Feedback condition showed higher scores (Immediate Feedback: \mbox{$M = 5.20$}, Staged Feedback: \mbox{$M = 5.63$}), with a statistically significant difference (\mbox{$p = .016$}, \mbox{$r = -0.333$}). This indicates a small-to-moderate effect, suggesting that students were better able to maintain their own writing voice.

Overall, these results indicate that the Staged Feedback condition was associated with more calibrated use of AI, greater ownership/authorship, and better preservation of writing voice than the Immediate Feedback condition.



\begin{table*}[ht]
\centering
\caption{\rebadd{Reliance on the three identically worded items (Mann--Whitney $U$, two-sided; Holm-adjusted $p$ across the three items; negative $r$ = Staged higher). IF = Immediate Feedback ($n=35$); SF = Staged Feedback ($n=36$); no missing responses. Items were not combined because internal consistency was low in SF ($\alpha = .40$; IF $\alpha = .72$).}}
\Description{Table of the three identically worded reliance items with Immediate and Staged means and standard deviations, Mann-Whitney U, raw and Holm-adjusted p, and rank-biserial r.}
\begin{tabular}{>{\raggedright\arraybackslash}p{0.34\textwidth}cccccc}
\toprule
\textbf{Item} & \textbf{IF M (SD)} & \textbf{SF M (SD)} & \textbf{$U$} & \textbf{$p$} & \textbf{$p_{\text{Holm}}$} & \textbf{$r$} \\
\midrule
Trusted the system enough to take its feedback seriously & 4.83 (0.95) & 5.06 (1.43) & 524.0 & .207 & .337 & $-.17$ \\
Did not assume the system was correct every time & 5.23 (1.06) & 5.61 (1.25) & 514.0 & .168 & .337 & $-.18$ \\
Used the system as guidance, not as the final authority & 5.43 (0.95) & 6.14 (0.87) & 374.0 & .002 & .006 & $-.41$ \\
\bottomrule
\end{tabular}
\label{tab:reliance-common-items}
\end{table*}

\subsection{Full Questionnaire}
\label{sec:appendix_full_questionnaire}
 
Participants responded to the following items on a 7-point Likert scale (1 = strongly disagree, 7 = strongly agree). Items were adapted to reflect the revision task and interaction with Revisage.

\subsubsection{Study 1}

\paragraph{Agency}
\begin{itemize}
\item I stayed in control of the revision decisions.
\item I decided whether to use or ignore the system's corrections.
\item I could revise the system's corrections in my own way.
\item The system supported my judgment rather than replacing it.
\item I decided what entered the final essay.
\item I could use the system's feedback without giving up my own writing goals.
\end{itemize}

\subsubsection{Study 2}
\paragraph{Immediate Feedback Condition}
\paragraph{Calibrated Reliance}
\begin{itemize}
    \item I trusted the system enough to take its feedback seriously.
    \item I did not assume the system was correct every time.
    \item I could tell when a correction fit my essay well.
    \item I could tell when a correction should be rejected or revised.
    \item I double-checked suggestions that seemed uncertain, generic, or off-target.
    \item I used the system as guidance, not as the final authority.
\end{itemize}
 
\paragraph{Ownership and Authorship}
\begin{itemize}
    \item The final essay feels like my work.
    \item I feel ownership over the final draft.
    \item I would be comfortable submitting this essay as mine.
    \item My contribution mattered more than the AI's in the essay.
    \item The AI overshadowed my contribution.
    \item I should be considered the primary author of the essay.
\end{itemize}
 
\paragraph{Voice Preservation}
\begin{itemize}
    \item The final essay still sounds like me.
    \item My stance and beliefs are preserved in the final essay.
    \item My tone is preserved in the final essay.
    \item My phrasing still feels natural to me.
    \item The revisions improved the essay without flattening my voice.
    \item I can recognize this as my writing rather than generic AI writing.
\end{itemize}
 
\paragraph{Staged Feedback Condition}
\label{sec:appendix_questionnaire_multilevel}

\paragraph{Calibrated Reliance}
\begin{itemize}
    \item When I opened the direct correction, I checked whether it matched my intention and stance.
    \item I used the direct correction as something to evaluate, not something to copy automatically.
    \item I trusted the system enough to take its feedback seriously.
    \item I did not assume the system was correct every time.
    \item Differences between the diagram and the hints/examples sometimes helped me notice possible problems in the feedback.
    \item I could tell when a suggestion should be followed, revised, or ignored.
    \item I double-checked feedback that seemed uncertain, generic, or inconsistent.
    \item I used the system as guidance, not as the final authority.
\end{itemize}
 
\paragraph{Ownership and Authorship}
\begin{itemize}
    \item The final essay feels like my work.
    \item I feel ownership over the final draft.
    \item I would be comfortable submitting this essay as mine.
    \item My contribution mattered more than the AI's in the essay.
    \item The AI overshadowed my contribution.
    \item I should be considered the primary author of the essay.
\end{itemize}
 
\paragraph{Voice Preservation}
\begin{itemize}
    \item The final essay still sounds like me.
    \item My stance and beliefs are preserved in the final essay.
    \item My tone is preserved in the final essay.
    \item My phrasing still feels natural to me.
    \item The revisions improved the essay without flattening my voice.
    \item I can recognize this as my writing rather than generic AI writing.
\end{itemize}
 
\section{Qualitative Coding and Analysis}
\label{sec:appendix_qualitative_coding}
 
This section provides additional methodological detail for the qualitative component of the study, which complements the quantitative findings by examining how writers interacted with the system during revision. In particular, the analysis focuses on how feedback influenced revision behavior, learner agency, calibrated reliance on AI, psychological ownership, and the preservation of argumentative voice.
 
\subsection{Codebook}
\label{sec:appendix_codebook}
 
\begin{table*}[ht]
\centering
\caption{Code Definitions}
\Description{Table defining the A, B, and C codes for argumentative revision, learner agency, and calibrated reliance.}
\begin{tabular}{l>{\raggedright\arraybackslash}p{11cm}}
\toprule
\textbf{Code} & \textbf{Definition} \\
\midrule
A1 Add       & Introduces or strengthens an argumentative element (claim, position, evidence, rebuttal, conclusion). \\
A2 Revise    & Improves or revises an existing argumentative element for clarity or precision. \\
A3 Ignore    & Cue is shown, but no related change is made. \\
B1 Pause $\ge$ 3 s & Pauses for at least 3 seconds before acting, suggesting deliberation. \\
B2 Compare   & Looks at multiple options or examples before making a choice. \\
B3 Self-repair & Fixes text without accepting the system suggestion. \\
B4 Consistency check & Checks earlier text or context to ensure consistency before editing. \\
C1 Over-acceptance & Accepts suggestion immediately without reflection (possible over-trust). \\
C2 Calibrated acceptance & Accepts suggestion after reflection (pause, compare, self-check). \\
C3 Modify    & Uses suggestion partially or adapts it creatively. \\
C4 Reject    & Rejects suggestion as unhelpful, biased, or wrong. \\
\bottomrule
\end{tabular}
\label{tab:code_definitions_wrapped}
\end{table*}
 
\begin{table*}[htbp]
\centering
\caption{Coding comparison between two raters across argumentative revision (A), learner agency (B), and calibrated reliance (C).}
\small
\begin{tabular}[t]{@{}llcccccc@{}}
\toprule
& & \multicolumn{3}{c}{\textbf{Coder 1}} & \multicolumn{3}{c}{\textbf{Coder 2}} \\
\cmidrule(lr){3-5} \cmidrule(lr){6-8}
\textbf{Student} & \textbf{Seg.} & \textbf{A} & \textbf{B} & \textbf{C} & \textbf{A} & \textbf{B} & \textbf{C} \\
\midrule
P1 & S-01 & A2 & B1 & C2 & A2 & B1 & C2 \\
P1 & S-02 & A2 & --- & C1 & A2 & --- & C1 \\
P1 & S-03 & A1 & B1 & C2 & A1 & B1 & C2 \\
P1 & S-04 & A2 & B1 & C2 & A2 & B1 & C2 \\
P2 & S-01 & A1 & B1 & C3 & A1 & B1 & C3 \\
P2 & S-02 & A3 & B1 & C4 & A3 & B1 & C4 \\
P2 & S-03 & \textbf{A2} & B1 & C2 & \textbf{A1} & B1 & C2 \\
P3 & S-01 & A2 & B1 & C3 & A2 & B1 & C3 \\
P3 & S-02 & A2 & B1 & C3 & A2 & B1 & C3 \\
P3 & S-03 & A2 & --- & \textbf{C1} & A2 & --- & \textbf{C2} \\
P3 & S-04 & \textbf{A1} & B1 & C2 & \textbf{A2} & B1 & C2 \\
P3 & S-05 & A2 & --- & C2 & A2 & --- & C2 \\
P4 & S-01 & \textbf{A2} & B1 & C3 & \textbf{A1} & B1 & C3 \\
P4 & S-02 & A2 & B4 & C3 & A2 & B4 & C3 \\
P4 & S-03 & \textbf{A1} & B1 & C3 & \textbf{A2} & B1 & C3 \\
P4 & S-04 & A1 & B1 & \textbf{C3} & A1 & B1 & \textbf{C2} \\
P4 & S-05 & A1 & B1 & C3 & A1 & B1 & C3 \\
P4 & S-06 & A2 & B1 & C3 & A2 & B1 & C3 \\
P4 & S-07 & A1 & B4 & C3 & A1 & B4 & C3 \\
P4 & S-08 & A2 & B1 & C3 & A2 & B1 & C3 \\
P5 & S-01 & A2 & B1 & C2 & A2 & B1 & C2 \\
P5 & S-02 & A2 & B3 & --- & A2 & B3 & --- \\
P5 & S-03 & A2 & B3 & C3 & A2 & B3 & C3 \\
P5 & S-04 & A1 & B1 & C3 & A1 & B1 & C3 \\
P5 & S-05 & A1 & B1 & C3 & A1 & B1 & C3 \\
P5 & S-06 & A2 & --- & C1 & A2 & --- & C1 \\
P6 & S-01 & A1 & B1 & C3 & A1 & B1 & C3 \\
P6 & S-02 & A3 & --- & C4 & A3 & --- & C4 \\
P6 & S-03 & A3 & B1 & C4 & A3 & B1 & C4 \\
P7 & S-01 & A2 & B4 & C3 & A2 & B4 & C3 \\
P7 & S-02 & A2 & B1 & C2 & A2 & B1 & C2 \\
P7 & S-03 & A2 & --- & C2 & A2 & --- & C2 \\
P7 & S-04 & A3 & B1 & C4 & A3 & B1 & C4 \\
P7 & S-05 & A3 & B1 & C4 & A3 & B1 & C4 \\
P7 & S-06 & A3 & B1 & C4 & A3 & B1 & C4 \\
P7 & S-07 & A2 & B1 & C3 & A2 & B1 & C3 \\
P7 & S-08 & A3 & --- & C4 & A3 & --- & C4 \\
\bottomrule
\end{tabular}\hspace{1.2em}
\begin{tabular}[t]{@{}llcccccc@{}}
\toprule
& & \multicolumn{3}{c}{\textbf{Coder 1}} & \multicolumn{3}{c}{\textbf{Coder 2}} \\
\cmidrule(lr){3-5} \cmidrule(lr){6-8}
\textbf{Student} & \textbf{Seg.} & \textbf{A} & \textbf{B} & \textbf{C} & \textbf{A} & \textbf{B} & \textbf{C} \\
\midrule
P8 & S-01 & A2 & --- & C3 & A2 & --- & C3 \\
P8 & S-02 & A2 & B4 & C3 & A2 & B4 & C3 \\
P8 & S-03 & A1 & --- & C3 & A1 & --- & C3 \\
P8 & S-04 & A1 & B1 & C3 & A1 & B1 & C3 \\
P8 & S-05 & A1 & B1 & C2 & A1 & B1 & C2 \\
P8 & S-06 & A1 & B1 & C2 & A1 & B1 & C2 \\
P8 & S-07 & A1 & B1 & C2 & A1 & B1 & C2 \\
P8 & S-08 & A2 & B4 & C2 & A2 & B4 & C2 \\
P9 & S-01 & A1 & --- & C1 & A1 & --- & C1 \\
P9 & S-02 & A3 & B4 & C4 & A3 & B4 & C4 \\
P9 & S-03 & A2 & B1 & C3 & A2 & B1 & C3 \\
P9 & S-04 & A2 & B1 & C2 & A2 & B1 & C2 \\
P9 & S-05 & A3 & B4 & C4 & A3 & B4 & C4 \\
P9 & S-06 & A2 & B2 & C3 & A2 & B2 & C3 \\
P9 & S-07 & A1 & B1 & C2 & A1 & B1 & C2 \\
P10 & S-01 & \textbf{A2} & B1 & C2 & \textbf{A1} & B1 & C2 \\
P10 & S-02 & \textbf{A1} & B1 & \textbf{C3} & \textbf{A2} & B1 & \textbf{C2} \\
P10 & S-03 & \textbf{A3} & \textbf{B1} & \textbf{C4} & \textbf{A1} & \textbf{B2} & \textbf{C3} \\
P10 & S-04 & \textbf{A2} & \textbf{B2} & \textbf{C3} & \textbf{A3} & \textbf{B1} & \textbf{C4} \\
P10 & S-05 & \textbf{A1} & B1 & C2 & \textbf{A2} & B1 & C2 \\
P10 & S-06 & \textbf{A2} & B4 & C4 & \textbf{A3} & B4 & C4 \\
P10 & S-07 & A2 & \textbf{B1} & C3 & A2 & \textbf{B2} & C3 \\
P11 & S-01 & A2 & B4 & C3 & A2 & B4 & C3 \\
P11 & S-02 & A2 & B3 & --- & A2 & B3 & --- \\
P11 & S-03 & A2 & B1 & C2 & A2 & B1 & C2 \\
P11 & S-04 & A1 & B1 & C3 & A1 & B1 & C3 \\
P11 & S-05 & A2 & B2 & \textbf{C3} & A2 & B2 & \textbf{C2} \\
P11 & S-06 & A3 & B4 & C4 & A3 & B4 & C4 \\
P11 & S-07 & A2 & B3 & --- & A2 & B3 & --- \\
P12 & S-01 & A2 & B1 & C2 & A2 & B1 & C2 \\
P12 & S-02 & A3 & B1 & C4 & A3 & B1 & C4 \\
P12 & S-03 & A2 & B3 & --- & A2 & B3 & --- \\
P12 & S-04 & A2 & \textbf{B4} & C3 & A2 & \textbf{B3} & C3 \\
P12 & S-05 & A3 & B4 & C4 & A3 & B4 & C4 \\
P12 & S-06 & A2 & B2 & C3 & A2 & B2 & C3 \\
P12 & S-07 & \textbf{A2} & \textbf{B1} & C1 & \textbf{A1} & \textbf{---} & C1 \\
\bottomrule
\end{tabular}
\footnote{Code definitions:
A1 = Add/Clarify, A2 = Strengthen/Revise, A3 = Ignore;
B1 = Pause $\ge$3 s, B2 = Compare, B3 = Self-repair, B4 = Consistency check;
C1 = Over-acceptance, C2 = Calibrated acceptance, C3 = Modify, C4 = Reject.
--- = No code assigned.}
\Description{Table of segment-level codes from two independent raters for participants P1 to P12 across argumentative revision, learner agency, and calibrated reliance; bold cells mark disagreements and dashes mark uncoded segments.}
\label{tab:coder_comparison_simplified}
\end{table*}
 
\subsection{Inter-rater Reliability}
\label{sec:appendix_irr}
 
Inter-rater reliability was assessed using Cohen's $\kappa$:
 
\[
\kappa = \frac{P_o - P_e}{1 - P_e}
\]
 
where $P_o$ denotes observed agreement and $P_e$ denotes expected agreement by chance.

Agreement was computed over $N = 73$ coded segments for argumentative revision, $N = 62$ for learner agency, and $N = 69$ for calibrated reliance. \rebadd{ Segments left uncoded (---) by either coder were excluded from that dimension, which explains the different sample sizes.} Table~\ref{tab:coder_comparison_simplified} presents the full coded dataset that was used to compute the reported scores.

Table~\ref{tab:irr_summary} summarizes the observed agreement and $\kappa$ values, corresponding to those reported in the main paper. These values indicate high agreement across all three coding dimensions.

\begin{table*}[ht]
\centering
\caption{Inter-rater reliability across coding dimensions}
\begin{tabular}{lcccc}
\toprule
\textbf{Dimension} & \textbf{N} & \textbf{Agreement} & \textbf{Percentage} & $\boldsymbol{\kappa}$ \\
\midrule
Argumentative Revision (A) & 73 & \rebrep{65/73}{62/73} & \rebrep{89.0\%}{84.9\%} & \rebrep{0.8190}{0.750} \\
Learner Agency (B) & 62 & \rebrep{57/62}{58/62} & \rebrep{91.9\%}{93.5\%} & \rebrep{0.8475}{0.877} \\
Calibrated Reliance (C) & 69 & 63/69 & 91.3\% & \rebrep{0.8715}{0.871} \\
\bottomrule
\end{tabular}
\label{tab:irr_summary}
\end{table*}
 
\paragraph{Disagreement Analysis.}
Disagreements were relatively infrequent and occurred primarily between adjacent categories. For example:
 
\begin{itemize}
    \item \textbf{Argumentative Revision:} differences between \textit{Add} (A1) and \textit{Revise} (A2), or \textit{Revise} (A2) and \textit{Ignore} (A3).
    \item \textbf{Learner Agency:} differences between \textit{Pause} (B1) and \textit{Compare} (B2), or \textit{Consistency check} (B4) and \textit{Self-repair} (B3).
    \item \textbf{Calibrated Reliance:} differences between \textit{Calibrated acceptance} (C2) and \textit{Modify} (C3), or \textit{Modify} (C3) and \textit{Reject} (C4).
\end{itemize}
 
These disagreements mainly reflected borderline cases in interpretation rather than consistent differences in how the raters applied the coding scheme.
 
\subsection{Stimulated-Recall Interview Guide}
\label{sec:appendix_interview_guide}
 
Stimulated-recall interviews were conducted immediately after the writing session. Participants were shown selected segments of their screen recordings and asked to explain their reasoning during revision.
 
The interviews followed a semi-structured format, focusing on how participants revised their arguments, made decisions during writing, and responded to the system's feedback.
 
\paragraph{Argumentative Revision.}
These questions examined how participants used the argument diagram and feedback to revise the structure of their essays:
 
\begin{itemize}
    \item How did the argument diagram help you revise the overall structure of your essay?
    \item How did the presence or missing markers influence the additions or deletions you made?
    \item What revisions did you make after clicking nodes for hints?
    \item How did location-based color cues guide your initial structural edits?
    \item What structural changes did you attempt using only visual cues?
    \item When you revealed direct suggestions, what did you adopt or reject?
    \item How did linked highlights influence how you edited specific sentences?
    \item How did the panel layout affect your revision workflow?
    \item Did color intensity influence which parts you revised first?
    \item Did the system encourage smaller, staged revisions?
\end{itemize}
 
\paragraph{Learner Agency.}
These questions examined how participants exercised control and decision-making during revision:
 
\begin{itemize}
    \item Did the diagram prompt you to pause and think about your argument?
    \item Did missing markers make you reflect on why an element was needed?
    \item Did staged hints encourage you to consider alternatives?
    \item Did color cues prompt reflection before editing?
    \item Did hints lead you to explain to yourself why a change was needed?
    \item Did explanations help you learn general principles for structuring arguments?
    \item Did linked highlights help you connect feedback with your revisions?
    \item Did panel summaries prompt evaluation before editing?
    \item Did color cues help you assess importance or severity?
    \item Did working incrementally increase reflection?
\end{itemize}
 
\paragraph{Calibrated Reliance.}
These questions examined how participants balanced their own judgment with system feedback:
 
\begin{itemize}
    \item How confident were you in balancing your own judgment with the diagram's suggestions?
    \item How did you decide whether missing markers matched your intent?
    \item How did staged hints affect your reliance on the system?
    \item How did visual cues influence your reliance on automation?
    \item How did you avoid over-relying on the system?
    \item How did on-demand access to suggestions affect your reliance?
    \item Did linking between diagram and text influence your dependence on feedback?
    \item How did the panel design affect your reliance on the system?
    \item How did you calibrate your trust in the color signals?
    \item How did the stepwise design influence your reliance on automation?
\end{itemize}
 
\section{Example Revision Trajectories and Analytic Procedure}
\label{sec:appendix_revision_trajectories}
 
\subsection{Analytic Procedure}
\label{sec:appendix_analytic_procedure}
 
The expert linguistic analysis followed a structured comparative procedure designed to examine how authorship and argumentative voice were preserved during revision. This analysis complements the quantitative measures by providing fine-grained insight into how students interpreted, adapted, or rejected system feedback during the revision process.
 
\paragraph{Step 1: Case selection.}
We selected a purposive subset of essays with complete system logs, including initial drafts, intermediate revisions, final drafts, and the system feedback displayed at each step. Cases were chosen from both the Immediate Feedback condition and the Staged Feedback condition to enable comparison across feedback structures.
 
We focused on cases where students made meaningful revisions, rather than only minor edits or simply viewing feedback without making changes. In particular, we selected essays where revisions involved changes to the argument, reasoning, or wording, so that we could examine how students responded to and used the system's feedback.
 
\paragraph{Step 2: Reconstruction of revision trajectories.}
For each essay, experts reconstructed the revision trajectory by aligning draft versions with the corresponding system feedback. This allowed us to identify how specific revisions were triggered and whether AI suggestions were adopted, modified, or rejected.
 
\paragraph{Step 3: Assessment of psychological ownership.}
Following prior work on psychological ownership~\cite{Pierce2001PsychologicalOwnershipTheory, Pierce2003StateOfPsychologicalOwnership}, we examined whether revisions reflected key dimensions of ownership, including writer control, self-investment, and the transformation of external suggestions into self-authored text. Indicators included selective adoption of feedback, paraphrasing of AI-proposed text, and integration of suggestions into the writer's own argumentative structure.
 
\paragraph{Step 4: Analysis of argumentative voice.}
To evaluate whether revisions preserved the writer's rhetorical presence, we conducted stance-and-engagement analysis drawing on established frameworks in L2 writing research~\cite{Hyland2005StanceEngagement, Zhao2013AuthorialVoice, Yoon2017Voice}. The analysis focused on discourse features such as self-mention, hedges, boosters, attitude markers, and evaluative positioning.
 
\paragraph{Step 5: Cross-condition comparison.}
Two linguistics experts compared Immediate Feedback and Staged Feedback cases to examine how different feedback designs shaped revision behavior, authorship attribution, and the preservation of argumentative voice.
 
To illustrate the expert linguistic analysis described in Section~\ref{sec:expert_linguistic_method}, we present representative revision trajectories from both the Immediate Feedback condition and the Staged Feedback condition. Excerpts are drawn from students' initial and final drafts. Minor edits were made for readability while preserving the original meaning. Relevant linguistic analysis is indicated through annotation.
 
\subsection{Immediate Feedback Condition Examples}
\label{sec:appendix_baseline_examples}
 
\begin{table*}[ht]
\centering
\caption{Immediate Feedback condition revision example}
\begin{tabular}{p{2.5cm} p{8cm} p{4cm}}
\toprule
\textbf{Stage} & \textbf{Text Excerpt} & \textbf{Annotation} \\
\midrule
Initial Draft & University education has become increasingly important in today's competitive world. Some people believe university education should be free for all students, while others disagree. & \\
Final Draft & University education has become increasingly important in today's competitive world. However, the question of whether it should be free or require payment has sparked debate. & Minor framing addition \\
\bottomrule
\end{tabular}
\end{table*}
 
\paragraph{Analysis.}
In the Immediate Feedback case, revisions were limited to local sentence additions and minor wording adjustments. The core argumentative structure and reasoning remained largely unchanged across drafts. Experts therefore categorized this pattern as \textit{surface-level revision}, where students made small improvements but did not substantially expand their arguments.
 
\subsection{Staged Feedback Condition Examples}
\label{sec:appendix_multilevel_examples}
 
\paragraph{Case A: Argument Expansion}
 
\begin{table*}[ht]
\centering
\caption{Staged Feedback condition example: argument expansion}
\begin{tabular}{p{2.5cm} p{8cm} p{4cm}}
\toprule
\textbf{Stage} & \textbf{Text Excerpt} & \textbf{Annotation} \\
\midrule
Initial Draft & University education free for all students faces huge financial pressure because the government needs to pay a large amount of public funds. & \\
Final Draft & University education free for all students faces huge financial pressure because the government needs to provide large public funding. In addition, it may reduce students' sense of responsibility for their studies. & Added consequence reasoning \\
\bottomrule
\end{tabular}
\end{table*}
 
\paragraph{Analysis.}
The final revision introduces additional causal reasoning and expands the argument by considering possible behavioral consequences (students' responsibility). Experts interpreted this pattern as \textit{transformational revision}, where the student elaborated the argument rather than directly inserting suggested text.
 
\paragraph{Case B: Evaluative and Policy Positioning}
 
\begin{table*}[ht]
\centering
\caption{Staged Feedback condition example: evaluative and policy positioning}
\begin{tabular}{p{2.5cm} p{8cm} p{4cm}}
\toprule
\textbf{Stage} & \textbf{Text Excerpt} & \textbf{Annotation} \\
\midrule
Initial Draft & So fair is fake, unfair is essential. To support poor students shouldn't be done this way. & \\
Final Draft & What's worse, it may lead to a decline in educational quality and waste of resources. Targeted aid is more equitable and efficient than universal free tuition. & Attitude marker (``what's worse''), evaluative language \\
\bottomrule
\end{tabular}
\end{table*}
 
\paragraph{Analysis.}
Here the student transformed a short evaluative claim into a more developed argument including consequences and policy alternatives. The final draft introduces an attitude marker (``what's worse'') and evaluative positioning (``more equitable and efficient''), strengthening the argumentative stance while maintaining the student's original position.

\end{document}